\documentclass[journal]{vgtc}   %final (journal style)

\onlineid{0}

\renewcommand{\manuscriptnotetxt}{}

\vgtccategory{Research}

\title{v-Means: A Visible and Explainable Clustering Algorithm}

\author{%
  \authororcid{Liantian Shan}{0009-0007-3502-8993}
  \and
  \authororcid{Robert S. Laramee}{0000-0002-3874-6145}
}

\authorfooter{
  \item
    Liantian Shan and Robert S. Laramee (corresponding author) are with the
    School of Computer Science, University of Nottingham, UK.
    E-mail: \{alyls10, Robert.Laramee\}@nottingham.ac.uk.
}

\abstract{Choosing the number of clusters in k-means is difficult when the groups in a scatterplot are not clearly separated. A criterion can suggest a value for k, but that value alone does not explain why two observations belong to the same cluster or why a boundary separates them. We present v-Means, a clustering algorithm that shows how clusters form without requiring the user to specify their number in advance. Starting from a two-dimensional scatterplot, v-Means compares the radial extents of neighboring angular sectors and recursively divides the point set where the difference exceeds a threshold. A step-by-step animation shows which observations determine each boundary. By following the intervals over which these decisions remain unchanged, we can also identify the nearest threshold at which two selected observations separate or rejoin. Across eight inputs, a threshold grid with spacing 0.01 missed 36 pairs that briefly changed their relationship. In a classroom questionnaire, 172 of 212 video-level responses indicated that the animation helped explain the clustering process.}

\keywords{Clustering, k-means, visual analytics, explainability, silhouette method}

\graphicspath{{figs/}{figures/}{pictures/}{images/}{./}}

\usepackage{tabu}
\usepackage{booktabs,tabularx}
\usepackage{longtable}
\usepackage{amsmath}
\usepackage{mathptmx}
\usepackage{algorithm}
\usepackage{algpseudocode}
\usepackage{stfloats}
\usepackage{placeins}
\usepackage[caption=false,font=footnotesize]{subfig}
\begin{document}
\hypersetup{pdfauthor={Liantian Shan, Robert S. Laramee}}

\firstsection{Introduction and Motivation}

\maketitle

A scatterplot colored by cluster shows which observations share a group. It gives little indication of which observations placed a boundary or how far a parameter would have to change to move it. In $k$-means, the analyst specifies the number of groups before fitting the model. A silhouette score can help compare candidate partitions~\cite{rousseeuw1987silhouettes}, and methods such as X-means and G-means select a count during fitting~\cite{pelleg2000x,hamerly2003learning}. Even when several settings produce the same count, individual observations can change groups.

v-Means forms clusters by comparing the radial extent of adjacent angular sectors in a two-dimensional scatterplot. A difference above a threshold marks a boundary. The algorithm repeats the comparison within the resulting regions, and the occupied terminal regions determine the cluster count. Its animation relates each boundary to the sector measurements that produced it. An analyst can inspect the partition as a whole and then examine an individual split, following the overview and details-on-demand approach of Shneiderman~\cite{shneiderman2003eyes}.

Our EuroVis poster introduced the radial rule, the animation, and an example based on hospital admissions~\cite{shan2026vmeansposter}. Here we determine the threshold intervals over which the recursive decisions remain unchanged. Given two observations, we use those intervals to find the nearest representable threshold in a specified range at which the observations separate or rejoin. We also measure how removing one observation changes the grouping of the remaining pairs. A classroom questionnaire examines viewers' recognition of the operations shown in the original animation.

\paragraph{Interpretation of a boundary.}
Definitions of interpretability vary across the literature~\cite{lipton2018mythos,saeed2023explainable,longo2024explainable}. Doshi-Velez and Kim~\cite{doshi2017towards} frame interpretation in terms of what a person can understand. Accounts of model transparency and explanation also distinguish inspecting the computation that produced a result from explaining that result after the model has run~\cite{arrieta2020explainable,rudin2019stop,gilpin2018explaining}. In v-Means, a boundary is traceable when a reader can inspect the two sector radii, the threshold against which their difference was tested, and the outcome of the comparison. Whether readers can use those quantities to explain a split is a separate empirical question. The task and the audience matter when evaluating an explanation~\cite{miller2019explanation,liao2021human,sperrle2021survey,kim2024human}. Our questionnaire measured recognition and perceived clarity.

\section{Related Work}

Table~\ref{tab:relatedwork} summarizes the key contributions discussed in this section, categorized by their primary focus.
We organize the related work around four themes: clustering surveys, 
$k$-selection methods, silhouette-based validation, and visible clustering systems.
%% ================================================================
%% UPDATED TABLE - Added "Related Survey Papers" category at top
%% Moved survey entries from other categories into this new group
%% ================================================================

\begin{table*}[!t]
\centering
\caption{Overview of related work on cluster validation and parameter selection.}
\label{tab:relatedwork}
\footnotesize
\setlength{\tabcolsep}{4pt}
\renewcommand{\arraystretch}{1.04}
\begin{tabularx}{\linewidth}{@{}>{\raggedright\arraybackslash}p{.235\linewidth}r>{\raggedright\arraybackslash}p{.192\linewidth}>{\raggedright\arraybackslash}X@{}}
\toprule
\textbf{Reference} & \textbf{Year} & \textbf{Category} & \textbf{Key Contribution} \\
\midrule
\multicolumn{4}{@{}l}{\bfseries Related Survey Papers} \\
Xu \& Wunsch~\cite{xu2005survey} & 2005 & Survey & Comprehensive taxonomy of clustering algorithms \\
Sedlmair et al.~\cite{sedlmair2012taxonomy} & 2012 & Survey / Taxonomy & Taxonomy of visual cluster separation factors in scatterplots \\
Xu \& Tian~\cite{xu2015comprehensive} & 2015 & Survey & Systematic comparison of modern clustering methods \\
Xu et al.~\cite{xu2016reviews} & 2016 & Survey & Categorization of $k$-selection strategies \\
Sperrle et al.~\cite{sperrle2021survey} & 2021 & Survey & Human-centered evaluation framework for ML systems \\
Liu et al.~\cite{liu2023visualization} & 2023 & Survey & Broad survey of visualization resources and methods \\
Kim et al.~\cite{kim2024human} & 2024 & Survey & Taxonomy of explanation evaluation across quality, human--AI interaction, and performance \\
\addlinespace[3pt]
\multicolumn{4}{@{}l}{\bfseries Human-Centered Evaluation and Explainability} \\
Miller~\cite{miller2019explanation} & 2019 & Conceptual & Social science perspective on explanation, emphasizing human expectations and cognitive processes \\
Liao et al.~\cite{liao2020questioning} & 2020 & Design Study & Question-based framework for designing user-centered explainable AI systems \\
\addlinespace[3pt]
\multicolumn{4}{@{}l}{\bfseries K-Selection Methods} \\
Calinski \& Harabasz~\cite{calinski1974dendrite} & 1974 & Statistical Index & CH index for variance ratio-based cluster quality \\
Rousseeuw~\cite{rousseeuw1987silhouettes} & 1987 & Internal Validation & Silhouette coefficient and graphical validation \\
Pelleg \& Moore~\cite{pelleg2000x} & 2000 & Automatic Selection & X-means with BIC-based cluster splitting \\
Tibshirani et al.~\cite{tibshirani2001estimating} & 2001 & Statistical Testing & Gap statistic using null reference distribution \\
Hamerly \& Elkan~\cite{hamerly2003learning} & 2003 & Automatic Selection & G-means with Gaussianity testing \\
Davies \& Bouldin~\cite{davies1979cluster} & 1979 & Internal Validation & DB index for separation and compactness \\
Peng et al.~\cite{peng2011mesh} & 2011 & Scientific Visualization & Hierarchical vector field clustering on unstructured meshes \\
Lancichinetti \& Fortunato~\cite{lancichinetti2012consensus} & 2012 & Ensemble Method & Consensus clustering for stability assessment \\
Packer et al.~\cite{packer2013visual} & 2013 & Visual Analytics & Interactive parameter steering for spatial clustering \\
Sacha et al.~\cite{sacha2017somflow} & 2017 & Visual Analytics & SOM-based guided exploration with provenance \\
Cavallo \& Demiralp~\cite{cavallo2018clustrophile} & 2018 & Visual Analytics & Guided clustering tours through parameter space \\
Shi et al.~\cite{shi2021quantitative} & 2021 & Elbow Refinement & Quantitative elbow detection via angle calculation \\
Schubert~\cite{schubert2023stop} & 2023 & Method Critique & Systematic critique of elbow criterion \\
Muharram et al.~\cite{muharram2024comparison} & 2024 & Empirical Study & Comparison of elbow, silhouette, and DBI methods \\
\addlinespace[3pt]
\multicolumn{4}{@{}l}{\bfseries Silhouette-Based Methods and Perceptual Validation} \\
Tatu et al.~\cite{tatu2010visual} & 2010 & Perceptual Study & Human perception vs. visual quality metrics \\
Sedlmair \& Aupetit~\cite{sedlmair2015data} & 2015 & Empirical Study & Data-driven evaluation of visual quality measures \\
L'Yi et al.~\cite{l2015xclusim} & 2015 & Visual Analytics & Interactive comparison of multiple clustering results \\
Kwon et al.~\cite{kwon2017clustervision} & 2017 & Interactive System & Human-in-the-loop visual supervision \\
Dinh et al.~\cite{dinh2019estimating} & 2019 & Categorical Data & Silhouette for categorical clustering (k-SCC) \\
Shutaywi \& Kachouie~\cite{shutaywi2021silhouette} & 2021 & Method Analysis & Silhouette in ensemble and kernel methods \\
Januzaj et al.~\cite{januzaj2023determining} & 2023 & Educational & Tutorial on silhouette score implementation \\
Jeon et al.~\cite{jeon2023clams} & 2023 & Perceptual Measure & CLAMS for perceptual ambiguity estimation \\
Bagirov et al.~\cite{bagirov2024finding} & 2024 & Optimization & CLUSCO algorithm with silhouette constraints \\
Blasilli et al.~\cite{blasilli2024towards} & 2024 & Perception Study & LLM-based analysis of clustering quality metrics \\
\addlinespace[3pt]
\multicolumn{4}{@{}l}{\bfseries Animated and Visible Clustering} \\
Fuchs et al.~\cite{fuchs2019educlust} & 2019 & Educational Tool & 
  EduClust: step-by-step animation for teaching clustering algorithms \\
Fuchs et al.~\cite{fuchs2020teaching} & 2020 & Experience Report & 
  EduClust in data science curricula over two years \\
Fuchs et al.~\cite{fuchs2024treeducation} & 2024 & Educational Tool & 
  TreEducation: animation-based pedagogy for treemap algorithms \\
Sondag et al.~\cite{sondag2025cluster} & 2025 & Visual Analytics & 
  Cluster-based visualization for interpreting random forests \\
\bottomrule
\end{tabularx}
\end{table*}

%% ================================================================
%% RESTRUCTURED SECTION 2
%% Change: New subsection 2.1 "Related Survey Papers" consolidating
%%         all survey/taxonomy papers. Remaining subsections renumbered.
%% ================================================================

\subsection{Related Survey Papers}

Several survey papers provide essential context for this work,
spanning clustering algorithms, the $k$-selection problem,
visualization, and explainability.

\textbf{Clustering Algorithm Surveys.}
Xu and Wunsch~\cite{xu2005survey} provide a comprehensive
taxonomy of clustering algorithms, establishing foundational
terminology still in use today. Xu and
Tian~\cite{xu2015comprehensive} update this perspective with
modern methods, offering systematic comparisons of computational
complexity, though their focus remains primarily on algorithmic
performance rather than interpretability or visual validation.
Most recently, Xu et al.~\cite{xu2016reviews} specifically
address the $k$-selection problem, categorizing strategies into
internal, external, and stability-based measures.

\textbf{Visualization Surveys.}
Liu et al.~\cite{liu2023visualization} provide a broad survey of
visualization resources, highlighting the importance of making
complex analytical methods understandable to diverse audiences.
Sedlmair et al.~\cite{sedlmair2012taxonomy} contribute a
taxonomy of factors affecting how humans perceive cluster
separation in scatterplots---factors that do not always align
with what computational metrics capture.

\textbf{Human-Centered Evaluation and Explainability Surveys.}
Sperrle et al.~\cite{sperrle2021survey} survey human-centered
evaluations of machine learning systems in visualization and HCI
contexts, organizing existing studies along dimensions such as
study design, model properties, interactions, and outcomes. They
observe that concepts like trust, interpretability, and
transparency are frequently used to motivate systems but are less
often assessed explicitly in evaluations. They define
interpretability as the property that holds \textit{``when users can
understand why a system behaves in a given way under given
circumstances''}~\cite{sperrle2021survey}.
Kim et al.~\cite{kim2024human} review user studies on explainable
AI and examine what makes explanations meaningful in practice.
They group evaluation criteria into three broad aspects: the
quality of the explanation itself, its role in human--AI
interaction, and its impact on task performance. Drawing on prior
work~\cite{miller2019explanation,liao2020questioning}, they note
that explainability is inherently tied to how users perceive and
make use of explanations, rather than being solely a property of
the underlying model.

These surveys collectively highlight a gap that our work
addresses. While they thoroughly document \textit{what} various
$k$-selection methods compute, they do not explain \textit{how}
those computations relate to geometric structure in the data or
\textit{why} a particular $k$ value makes visual sense for a
given distribution. Our contribution is not an optimal algorithm
or validation index but a visual analytics system that bridges the
gap between numerical scores and human understanding, making the
clustering rationale transparent and verifiable.

\subsection{Selecting Values of k}

\textbf{Elbow Method}: Determining the appropriate number of clusters remains one of the most challenging aspects of clustering analysis. The classic elbow method, despite its popularity, has faced increasing scrutiny in recent years. Shi et al.~\cite{shi2021quantitative} attempt to address this subjectivity by introducing a quantitative discriminant method based on angle calculations, though this still requires the curve to have a discernible bend. Schubert~\cite{schubert2023stop} argues convincingly that practitioners should stop relying on the elbow criterion for k-means, pointing out its subjective nature and proposing alternatives such as the Calinski-Harabasz (CH) index~\cite{calinski1974dendrite} and Gap statistic~\cite{tibshirani2001estimating}. The difficulty lies not only in identifying where the ``elbow'' occurs on a cost curve, but in the fact that many real datasets simply don't exhibit a clear elbow at all. Meanwhile, empirical comparisons like that of Muharram et al.~\cite{muharram2024comparison} show that different internal validation indices---elbow, silhouette, and Davies-Bouldin~\cite{davies1979cluster}---often disagree on the optimal k, leaving analysts uncertain about which measure to trust.

\textbf{Statistical approaches} have provided more rigorous frameworks for k selection. The CH index~\cite{calinski1974dendrite}, which measures the ratio of between-cluster to within-cluster variance, has proven robust across various clustering contexts. The Gap statistic~\cite{tibshirani2001estimating} compares the within-cluster dispersion to that expected under a null reference distribution, offering a principled way to detect when adding clusters provides meaningful structure rather than just fitting noise. The Davies-Bouldin index~\cite{davies1979cluster} takes a different tack by directly measuring cluster separation and compactness. Yet all these methods share a common limitation: they evaluate a fixed set of candidate k values and require the analyst to run clustering multiple times.

\textbf{Automatic Methods:} To avoid exhaustive searching, several automated methods have emerged that dynamically determine k during the clustering process itself. X-means~\cite{pelleg2000x} extends k-means by using Bayesian Information Criterion (BIC) to decide whether to split clusters, while G-means~\cite{hamerly2003learning} employs statistical tests for Gaussianity to guide hierarchical splitting. These approaches are elegant in theory but can be sensitive to initialization and may not capture the hierarchical or multi-scale structure often present in real data. Consensus clustering~\cite{lancichinetti2012consensus}, which aggregates results from multiple runs with resampling, offers another angle by emphasizing stability rather than optimality.

\textbf{Visual Analytics:} The visual analytics community has recognized that k selection is not just a computational problem but a sensemaking challenge. Packer et al.~\cite{packer2013visual} demonstrate how visual analytics can steer parameter selection for spatial clustering through heuristic guidance. In the domain of scientific visualization, Peng et al.~\cite{peng2011mesh} introduce a hierarchical vector field clustering algorithm that automatically generates clusters on unstructured meshes from computational fluid dynamics (CFD). Their bottom-up approach combines vector field properties (velocity magnitude and direction) with mesh resolution into a unified error-driven distance measure, allowing users to interactively control the level of detail without pre-specifying the number of clusters. This work demonstrates the value of combining automatic clustering with user-driven exploration, and shares our philosophy that cluster hierarchies can be generated automatically according to data properties. However, their focus is on simplifying complex CFD data rather than making the clustering rationale itself visible and explainable.
XCluSim~\cite{l2015xclusim} enables interactive comparison of multiple clustering results through coordinated visual views. SOMFlow~\cite{sacha2017somflow} combines self-organizing maps with analytic provenance to support exploratory analysis, while Clustrophile 2~\cite{cavallo2018clustrophile}
provides guided tours through the parameter space, helping analysts understand how different k values reveal different structural patterns. More recently, Sondag et al.~\cite{sondag2025cluster} apply clustering 
to random forest interpretation, grouping similar decision trees to help 
users understand model behaviour without examining each tree individually. These systems acknowledge that cluster analysis is inherently exploratory and that the \textit{``right''} k often depends on the analytical question being asked rather than being an objective property of the data.

\subsection{The Silhouette Method}
Our method is partially inspired by Rousseeuw's silhouette coefficient~\cite{rousseeuw1987silhouettes}, one of the most widely adopted internal validation measures for cluster analysis. Its appeal lies in its intuitive geometric interpretation: for each point, the silhouette value quantifies how well it fits within its assigned cluster compared to neighboring clusters. Values near 1 indicate good clustering, values near 0 lie on boundaries, and negative values suggest poor assignment.

\textbf{Silhouette Scores:} Despite its popularity in practice, the relationship between silhouette scores and actual cluster quality is more nuanced than often assumed. The method has been extended to categorical data by Dinh et al.~\cite{dinh2019estimating}, who develop the k-SCC algorithm to handle non-Euclidean distance measures, though this comes with its own computational trade-offs. Shutaywi and Kachouie~\cite{shutaywi2021silhouette} examine silhouette analysis across various machine learning contexts including ensemble clustering and kernel methods, finding that while generally reliable, the measure can be misleading when clusters have different densities or sizes. Educational resources like those from Januzaj et al.~\cite{januzaj2023determining} often present silhouette scoring as straightforward, but experienced practitioners know that maximizing silhouette values doesn't always yield the most interpretable or useful clustering structure.

\textbf{Optimization:} Some researchers have attempted to directly optimize for silhouette constraints during clustering. Bagirov et al.~\cite{bagirov2024finding} develop the CLUSCO algorithm, which treats silhouette criteria as explicit objectives to find compact and well-separated clusters through nonsmooth optimization. This approach is interesting but computationally intensive, and it raises a fundamental question: should we optimize for the measure itself, or use the measure to evaluate what we've found?

\textbf{Human-Centered Visual Analytics:} 
The visual analytics perspective has added another layer of complexity to how we think about silhouette and cluster quality more broadly. Tatu et al.~\cite{tatu2010visual} compare visual quality metrics against human perception in 2D projections, revealing systematic discrepancies. Sedlmair and Aupetit~\cite{sedlmair2015data} conduct a data-driven evaluation of visual quality measures, finding that perceptual factors often dominate over purely geometric ones when analysts interpret visualizations. 
ClusterVision~\cite{kwon2017clustervision} embodies a different philosophy: rather than trying to perfect automatic metrics, it puts humans in the loop to supervise and steer the clustering process interactively, acknowledging that cluster validity is ultimately a human judgment grounded in domain knowledge and analytical goals.
The gap between computational metrics and human judgment has motivated new approaches. Jeon et al.~\cite{jeon2023clams} introduce CLAMS (Cluster Ambiguity Measure), which explicitly accounts for perceptual variability in visual clustering by modeling how different viewers might interpret the same scatterplot differently. Blasilli et al.~\cite{blasilli2024towards} take this further by using GPT-4o to analyze clustering quality metrics from a perception-based perspective, finding that traditional measures like silhouette often fail to capture what makes clusters visually convincing.
These developments suggest that while the silhouette method provides a useful quantitative baseline, it cannot be the sole arbiter of cluster quality---particularly when visualization is involved. The measure captures geometric properties but misses perceptual salience, ignores hierarchical structure, and assumes that ``tighter and more separated'' is always better, which isn't necessarily true when exploring multi-scale patterns or overlapping distributions.

Our work differs from these approaches in three ways. First, rather than proposing a new automatic k-selection algorithm or validation metric, we make the validation process itself visible through animation frames that expose how distance metrics and gradient boundaries unfold geometrically. Second, the method can be run automatically, without the user choosing a value for $k$. Third, our focus is pedagogical: we optimize not for finding the ``right'' k but for understanding why a particular k makes geometric sense for a given dataset. The result is not a better clustering algorithm but a better way to understand how clustering algorithms arrive at their results.

\textbf{Clarification of Scope.}
For clarity, we explicitly state what this work aims to achieve and what it does not.
\textit{Our goals are}: (1)~\textbf{explainability}---every clustering decision can be traced to an observable geometric feature; (2)~\textbf{visibility}---the cluster formation process is revealed through step-by-step animation; and (3)~\textbf{automatic $k$}---the algorithm determines the number of clusters without user specification.
\textit{Our goals are not}: optimal cluster separation, minimal within-cluster variance, or outperforming existing clustering algorithms on standard benchmarks. 
We do not claim to produce more accurate clusters than k-means, X-means, or silhouette-optimized methods in terms of traditional metrics. 
Rather, our contribution is a visual analytics system that makes the clustering rationale transparent. 
This foundation can serve as a basis for future work in \textit{visible and explainable optimization} and \textit{visible and explainable cluster separation}, where users not only see the final result but understand the geometric reasoning behind it.

\begin{figure*}[!t]
\centering
\includegraphics[width=\linewidth]{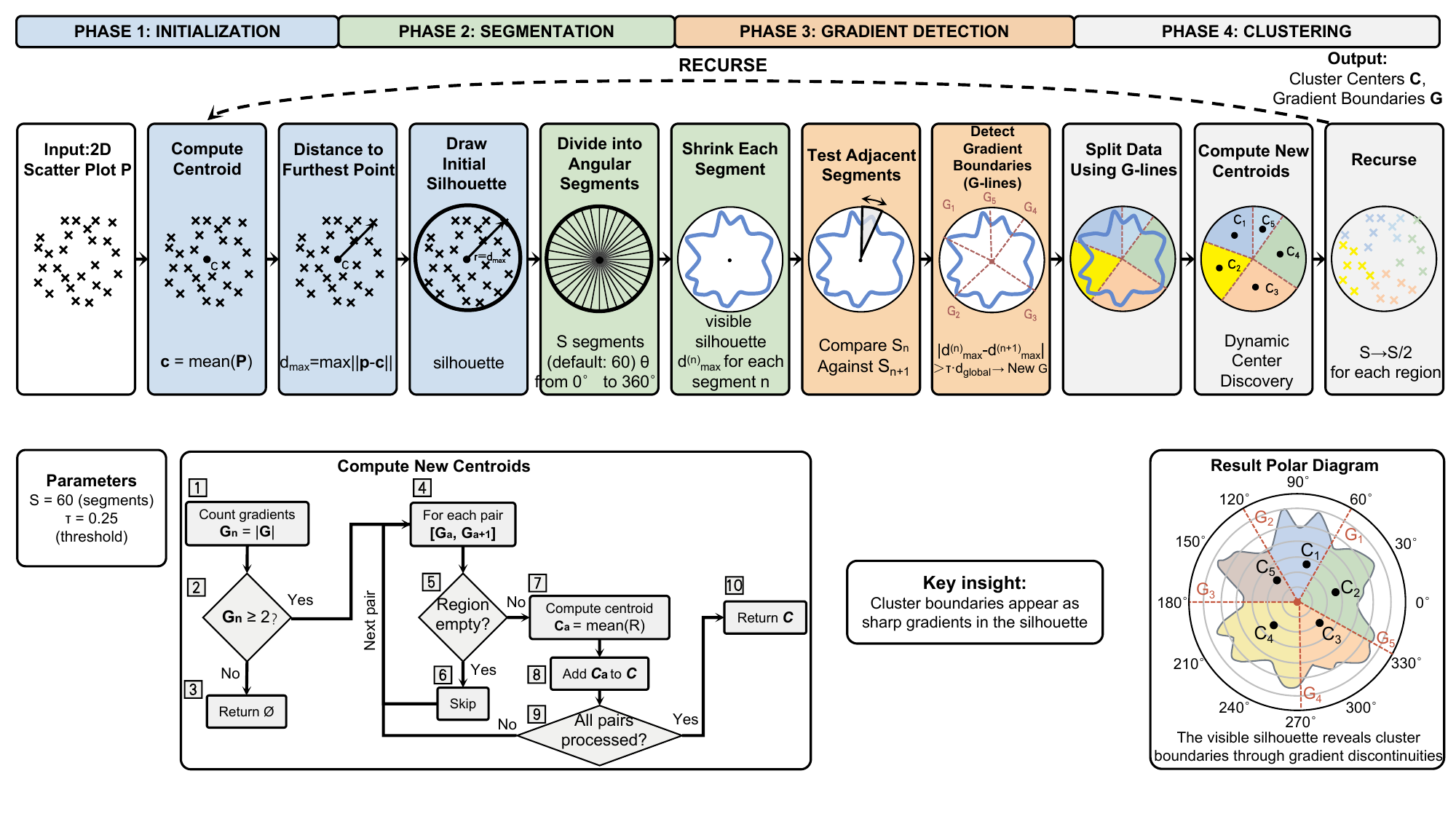}
\caption{The v-Means pipeline. From left to right, the algorithm initializes the center and bounding radius, measures radial extent in angular sectors, detects boundaries between adjacent sectors, and computes new centers for occupied regions. The dashed arrow shows where recursion returns to the center calculation. Below, the flowchart details the centroid update and the polar diagram illustrates five occupied regions.}
\label{fig:pipeline}
\end{figure*}

\begin{figure*}[!t]
\centering
\includegraphics[width=1\linewidth]{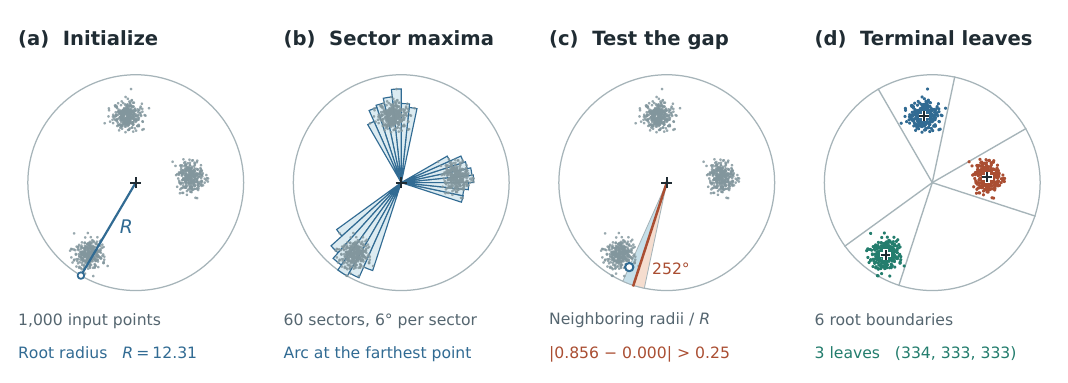}
\caption{Four stages of v-Means on 1,000 Blobs observations (seed 42), with the centroid, 60 sectors, $\tau=0.25$, and one child level. (a) The cross marks the root centroid; the radius $R$ reaches the farthest observation. (b) Each occupied sector ends at its farthest point. (c) At $252^\circ$, the blue-ringed point sets one sector radius at $0.856R$. The neighboring sector is empty, so the difference exceeds the threshold. (d) Six root boundaries delimit three occupied regions. Color shows final leaf membership and crosses mark leaf centroids. The four panels share the same coordinates and scale.}
\label{fig:overview}
\end{figure*}
\subsection{Visible Clustering}
The idea of making clustering processes visible through animation has been explored primarily in educational contexts. Fuchs et al.~\cite{fuchs2019educlust} present EduClust, a web-based application that combines interactive visualizations with step-by-step animations to help students understand algorithms such as k-means, hierarchical clustering, and DBSCAN. A follow-up experience report~\cite{fuchs2020teaching} documents its use over two years in data science curricula, confirming that visual, interactive exploration of algorithmic steps aids student comprehension. The same research group later applies similar principles to treemap layout algorithms with TreEducation~\cite{fuchs2024treeducation}, demonstrating that animation-based pedagogy generalizes beyond clustering to other visualization techniques.

While these systems provide valuable pedagogical support, they focus on illustrating \textit{how} standard algorithms execute rather than presenting a novel algorithm that also explains \textit{why} clusters emerge where they do. Their animations walk through the mechanics of an already-specified procedure without exposing the geometric structure that motivates it. EduClust, for instance, still requires users to specify $k$ in advance for partition-based methods, so the visualization illustrates the consequences of a user's choice rather than evidence in the data itself. A step-by-step replay of centroid updates can be faithful to the algorithm without being explanatory about the data. Our work differs in two respects. First, we propose a novel algorithm that automatically detects cluster boundaries through gradient analysis, eliminating the need for a predefined $k$. Second, rather than animating the internal mechanics of established algorithms, our framework reveals the geometric rationale behind cluster formation---making visible not just the steps, but the underlying spatial data structure that justifies those steps.

% \subsection{Summary of Related Work}

% Table~\ref{tab:relatedwork} summarizes the key contributions discussed in this section, categorized by their primary focus.

\section{v-Means Clustering Algorithm}
\label{sec:algorithm}

\subsection{The v-Means Algorithm}
\label{sec:overview}

Figures~\ref{fig:pipeline} and~\ref{fig:overview} show the recursive partition of a two-dimensional point set $\mathcal{P}$. At each node, radial comparisons determine a set of boundary angles $\mathcal{G}$ and the observations assigned to each child. The output comprises the terminal regions and their centroids $\mathcal{C}$.

\begin{figure}[!htbp]
\centering
\includegraphics[width=1\linewidth]{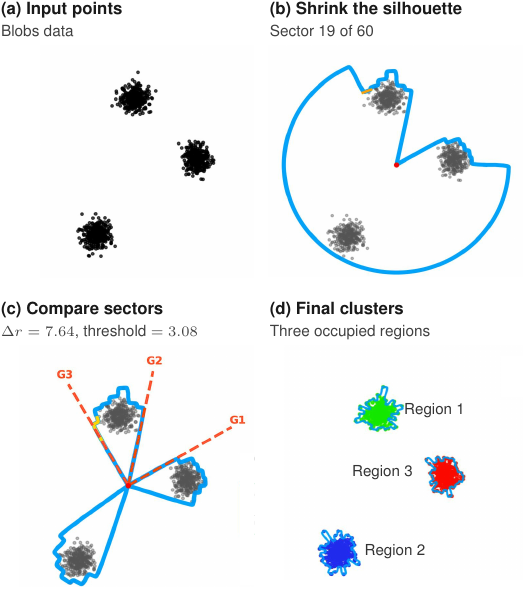}
\caption{Four frames from the Blobs animation. (a) Input observations. (b) The silhouette shrinks to the farthest point in each occupied sector. (c) At the illustrated comparison, the difference in radii (7.64) exceeds the threshold (3.08). Dashed rays mark detected boundaries. (d) The animation ends with three occupied regions.}
\label{fig:animation}
\end{figure}
Algorithm~\ref{alg:polar_clustering} starts with the centroid $\mathbf c=\operatorname{mean}(\mathcal P)$ and the root radius $d_{\mathrm{global}}=\max_{p\in\mathcal P}\|p-\mathbf c\|$. At each node, the algorithm divides $[0,2\pi)$ into $s$ equal sectors about the local centroid. The silhouette extends to the farthest observation in each sector. An empty sector has radius zero. For adjacent sectors $s(n)$ and $s(n+1)$, their common edge becomes a radial boundary (G-line) when

\begin{equation}
|d_{\max}^{(s(n))} - d_{\max}^{(s(n+1))}| > \tau \cdot d_{\text{global}}
\label{eq:gradient}
\end{equation}
with indices taken cyclically. The threshold is a fraction of the root radius at every depth. A single distant observation can set a sector's maximum. Interior observations affect the comparison if they shift the centroid or change a sector maximum. Figure~\ref{fig:animation} shows the measurements and boundaries in the Blobs animation.

Consecutive boundary rays delimit half-open angular intervals, including the interval across $0$. Algorithm~\ref{alg:dynamic_center} assigns each observation to one interval and computes the centroid of each occupied region. A singleton or a node with fewer than two boundary rays becomes a leaf. Otherwise, the algorithm recurses on each occupied child with $\max(2,\lfloor s/2\rfloor)$ sectors until the depth limit is reached. The desktop default permits one child level. Appendix~\ref{app:reproduce} describes how to inspect the recorded comparisons.

\begin{algorithm}[!tb]
\caption{Recursive v-Means clustering}
\label{alg:polar_clustering}
\small
\raggedright
\textbf{Input}\enspace Nonempty point set $\mathcal P$, sector count $s\geq 2$,
threshold ratio $\tau$, and depth limit $D$.\\
\textbf{Output}\enspace Leaf memberships and centers, with boundary angles
recorded for each visited region.\\
\textbf{Defaults}\enspace $s=60$, $\tau=0.25$, $D=1$. Start at depth $d=0$.
\par\smallskip
\begin{algorithmic}
\Procedure{Analyze}{$\mathcal P,s,d_{\rm global},d$}
  \State $\mathbf c\gets\operatorname{mean}(\mathcal P)$
  \If{$|\mathcal P|=1$}
    \State Record $(\mathcal P,\mathbf c)$ as a leaf and \Return
  \EndIf
  \State Compute polar coordinates $(r_i,\theta_i)$ about $\mathbf c$
  \State At the root ($d=0$), set $d_{\rm global}\gets\max_i r_i$
  \State Divide the circle into $s$ equal sectors
  \State In each sector, take the largest $r_i$ (zero if empty)
  \State Record in $\mathcal G$ the edges satisfying Eq.~\eqref{eq:gradient}
  \If{$|\mathcal G|<2$}
    \State Record $(\mathcal P,\mathbf c)$ as a leaf and \Return
  \EndIf
  \For{each $(R,\mathbf c_R)$ from \Call{ComputeNewCentroids}{$\mathcal P,\mathcal G$}}
    \If{$d<D$}
      \State $s'\gets\max(2,\lfloor s/2\rfloor)$
      \State \Call{Analyze}{$R,s',d_{\rm global},d+1$}
    \Else
      \State Record $(R,\mathbf c_R)$ as a leaf
    \EndIf
  \EndFor
\EndProcedure
\end{algorithmic}
\end{algorithm}

\subsection{Parameter Sensitivity Analysis}
\label{sec:params}
\begin{figure}[!htbp]
    \centering
    \includegraphics[width=0.95\columnwidth]{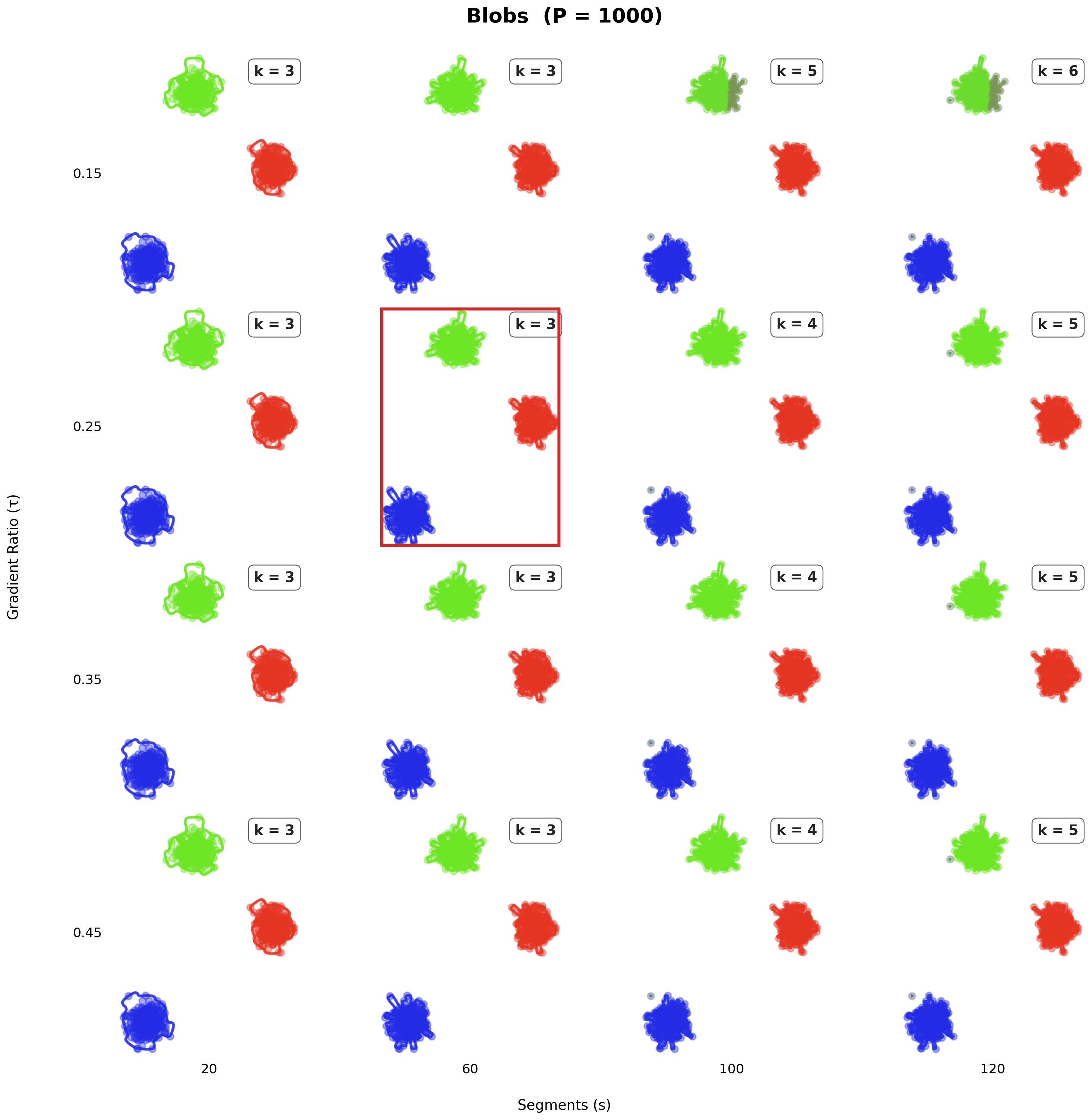}
    \caption{Parameter grid for Blobs. At $s=60$, each threshold produces three leaves. At $s=100$ or $s=120$, additional leaves appear.}
    \label{fig:param_grid_blobs}
\end{figure}

\begin{figure}[!htbp]
    \centering
    \includegraphics[width=0.95\columnwidth]{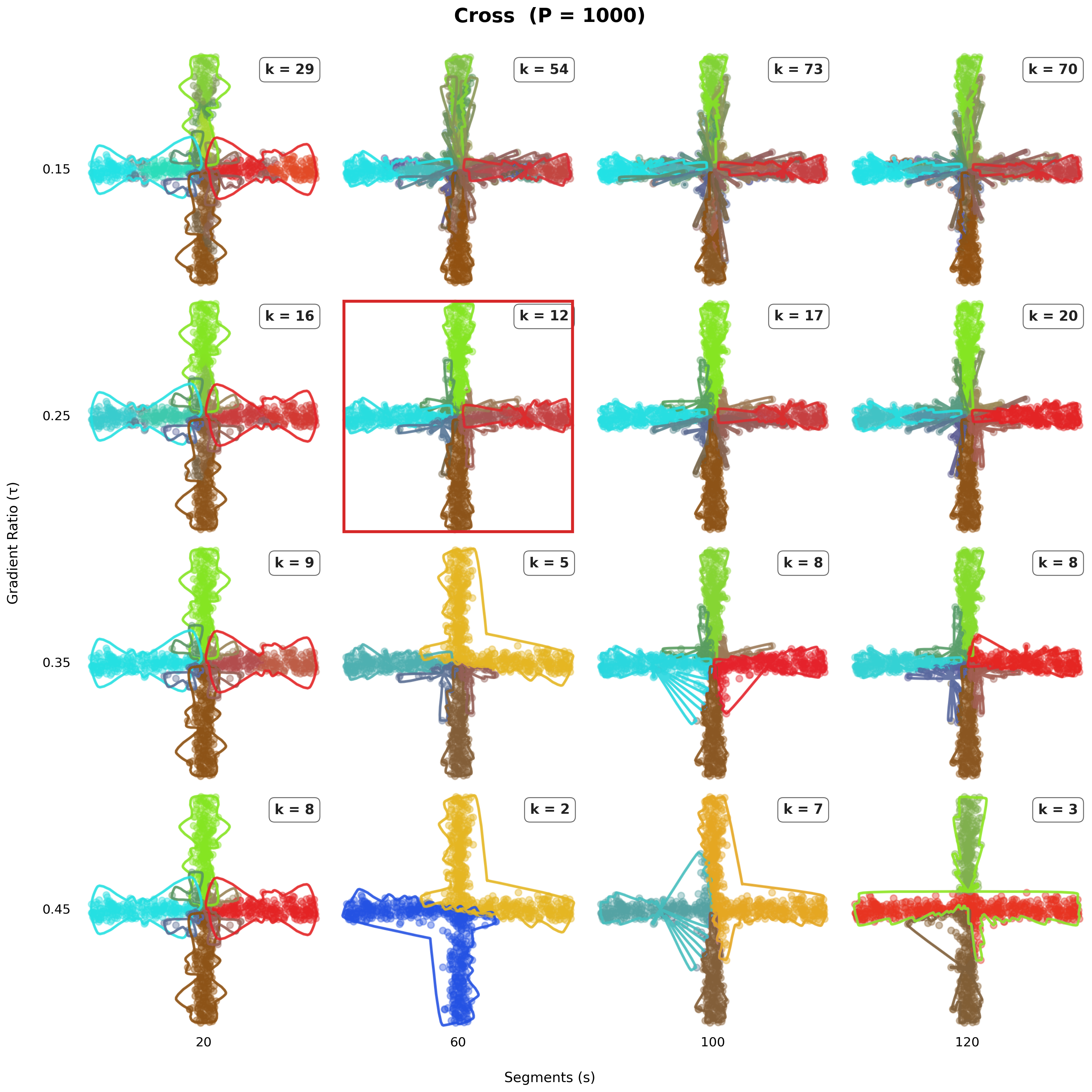}
    \caption{Parameter grid for Cross. At $s=60$ the leaf count ranges from two to 54.}
    \label{fig:param_grid_cross}
\end{figure}

\begin{figure}[!htbp]
    \centering
    \includegraphics[width=0.95\columnwidth]{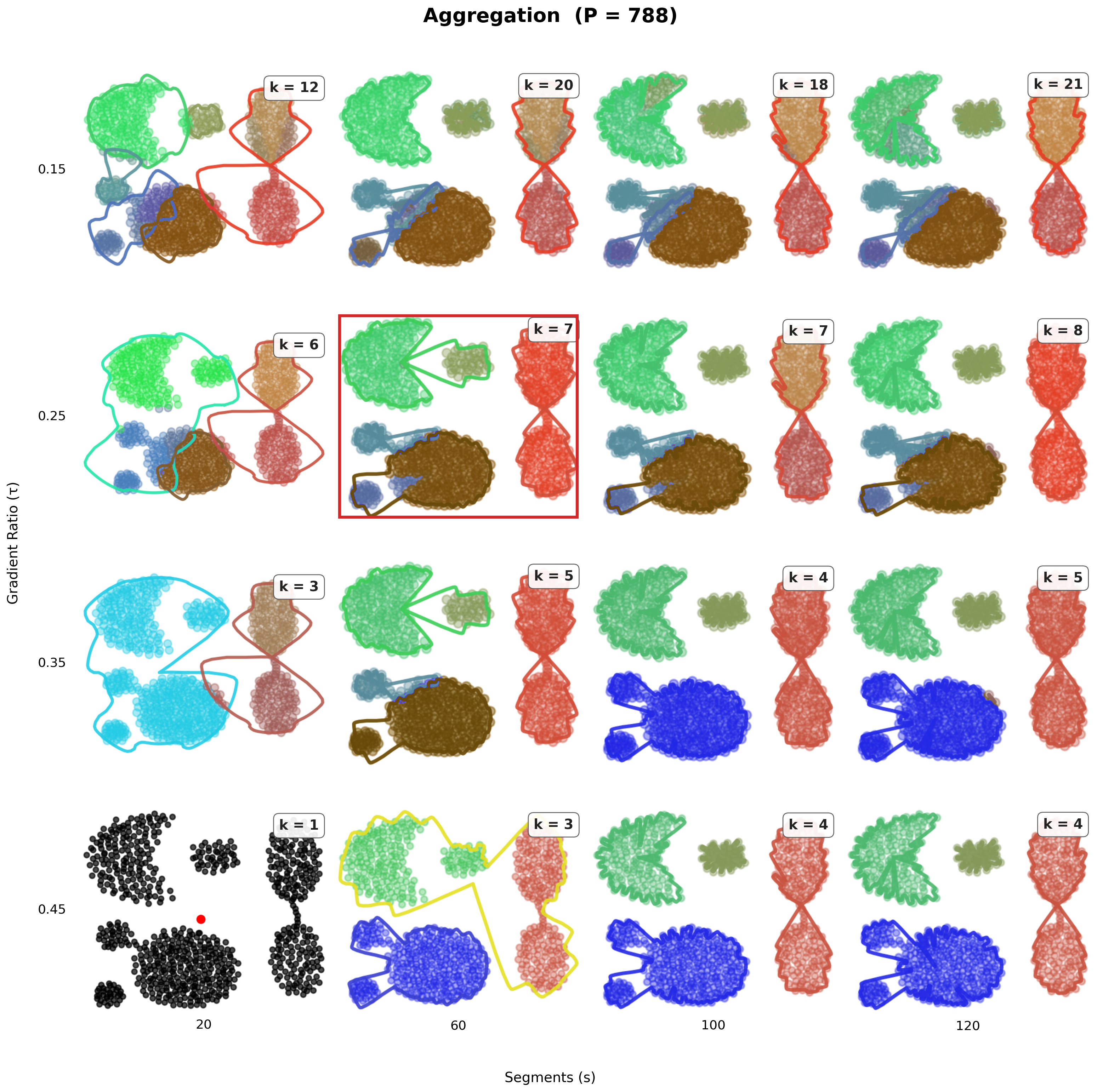}
    \caption{Parameter grid for Aggregation. The default setting produces seven leaves.}
    \label{fig:param_grid_aggregation}
\end{figure}

\begin{figure}[!htbp]
    \centering
    \includegraphics[width=0.95\columnwidth]{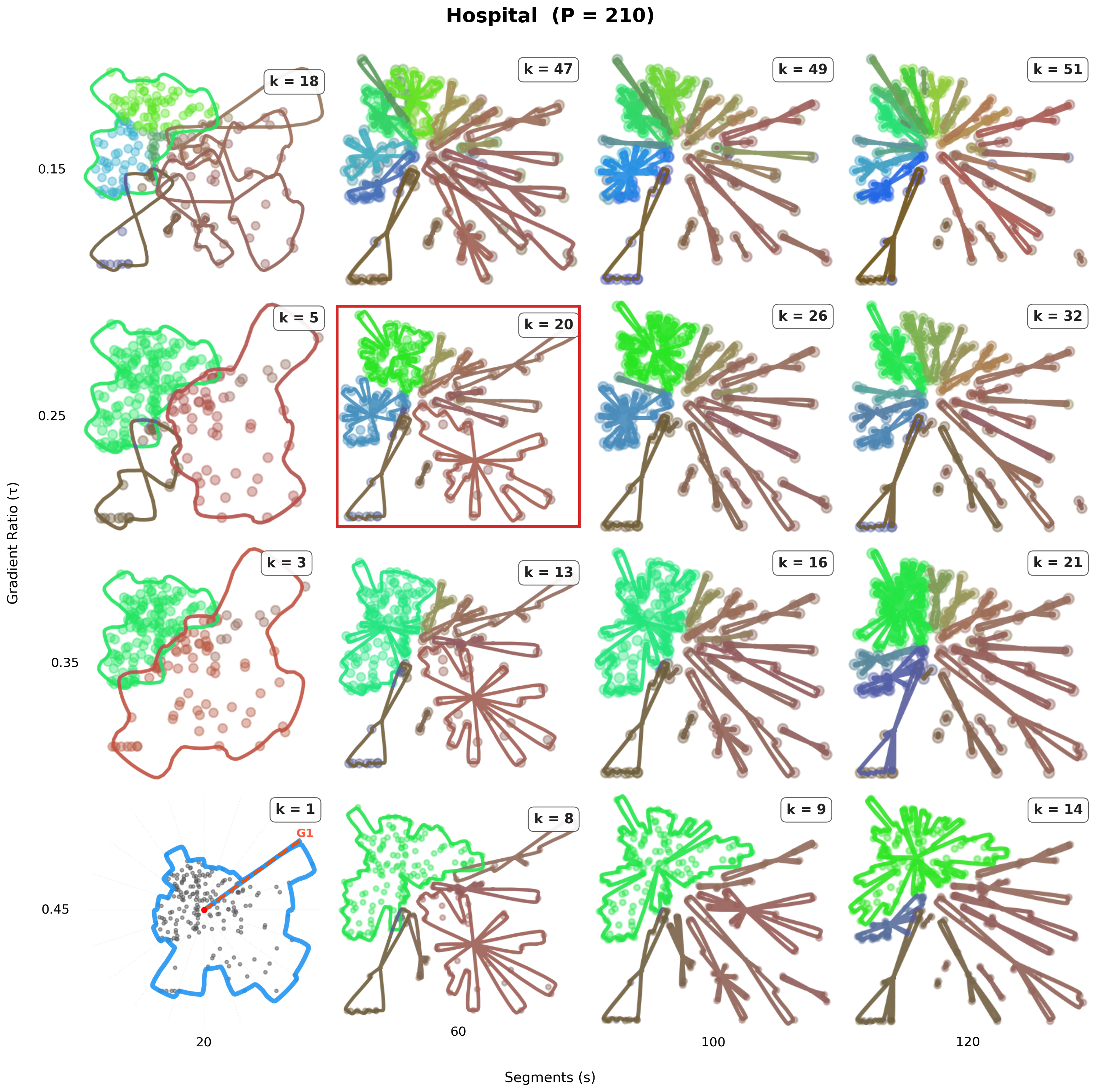}
    \caption{Archived parameter grid for Hospital Admissions. The legend in each panel reports the leaf count for that setting.}
    \label{fig:param_grid_hospital}
\end{figure}

The sector count $s$ sets the angular resolution, and $\tau$ sets the minimum difference in radial extent required for a boundary. Increasing $\tau$ can remove a boundary at a fixed node. A change in child membership can in turn introduce or remove boundaries at deeper levels. Tables~\ref{tab:grid_blobs}--\ref{tab:grid_hospital} give the resulting leaf counts across four thresholds and four sector counts~\cite{pedregosa2011scikit,gionis2007clustering,ONS2026}. Figures~\ref{fig:param_grid_blobs}--\ref{fig:param_grid_hospital} show the corresponding partitions, with the default setting ($s=60$, $\tau=0.25$) outlined in red. Appendix~\ref{app:grids} gives the full-size grids.

\begin{table}[!htbp]
\centering
\caption{Blobs ($P=1000$). Leaf-cluster count as a function of $\tau$ and $s$.}
\label{tab:grid_blobs}
\small
\setlength{\tabcolsep}{3pt}
\renewcommand{\arraystretch}{1.08}
\begin{tabular*}{\linewidth}{@{}l@{\extracolsep{\fill}}rrrr@{}}
\toprule
 & \multicolumn{4}{c@{}}{Angular segments ($s$)} \\
\cmidrule(l){2-5}
Threshold $\tau$ & 20 & \textbf{60} & 100 & 120 \\
\midrule
0.15 &  3 &  3 &  5 &  6 \\
\textbf{0.25} &  3 &  \textbf{3} &  4 &  5 \\
0.35 &  3 &  3 &  4 &  5 \\
0.45 &  3 &  3 &  4 &  5 \\
\bottomrule
\end{tabular*}
\end{table}

\begin{table}[!htbp]
\centering
\caption{Cross ($P=1000$). Leaf-cluster count as a function of $\tau$ and $s$.}
\label{tab:grid_cross}
\small
\setlength{\tabcolsep}{3pt}
\renewcommand{\arraystretch}{1.08}
\begin{tabular*}{\linewidth}{@{}l@{\extracolsep{\fill}}rrrr@{}}
\toprule
 & \multicolumn{4}{c@{}}{Angular segments ($s$)} \\
\cmidrule(l){2-5}
Threshold $\tau$ & 20 & \textbf{60} & 100 & 120 \\
\midrule
0.15 & 29 & 54 & 73 & 70 \\
\textbf{0.25} & 16 & \textbf{12} & 17 & 20 \\
0.35 &  9 &  5 &  8 &  8 \\
0.45 &  8 &  2 &  7 &  3 \\
\bottomrule
\end{tabular*}
\end{table}

\begin{table}[!htbp]
\centering
\caption{Aggregation ($P=788$). Leaf-cluster count as a function of $\tau$ and $s$.}
\label{tab:grid_aggregation}
\small
\setlength{\tabcolsep}{3pt}
\renewcommand{\arraystretch}{1.08}
\begin{tabular*}{\linewidth}{@{}l@{\extracolsep{\fill}}rrrr@{}}
\toprule
 & \multicolumn{4}{c@{}}{Angular segments ($s$)} \\
\cmidrule(l){2-5}
Threshold $\tau$ & 20 & \textbf{60} & 100 & 120 \\
\midrule
0.15 & 12 & 20 & 18 & 21 \\
\textbf{0.25} &  6 & \textbf{7}  &  7 &  8 \\
0.35 &  3 &  5 &  4 &  5 \\
0.45 &  1 &  3 &  4 &  4 \\
\bottomrule
\end{tabular*}
\end{table}

\begin{table}[!htbp]
\centering
\caption{Hospital ($P=210$). Leaf-cluster count as a function of $\tau$ and $s$.}
\label{tab:grid_hospital}
\small
\setlength{\tabcolsep}{3pt}
\renewcommand{\arraystretch}{1.08}
\begin{tabular*}{\linewidth}{@{}l@{\extracolsep{\fill}}rrrr@{}}
\toprule
 & \multicolumn{4}{c@{}}{Angular segments ($s$)} \\
\cmidrule(l){2-5}
Threshold $\tau$ & 20 & \textbf{60} & 100 & 120 \\
\midrule
0.15 & 18 & 47 & 49 & 51 \\
\textbf{0.25} &  5 & \textbf{20} & 26 & 32 \\
0.35 &  3 & 13 & 16 & 21 \\
0.45 &  1 &  8 &  9 & 14 \\
\bottomrule
\end{tabular*}
\end{table}

\begin{figure}[!htbp]
    \centering
    \includegraphics[width=\columnwidth]{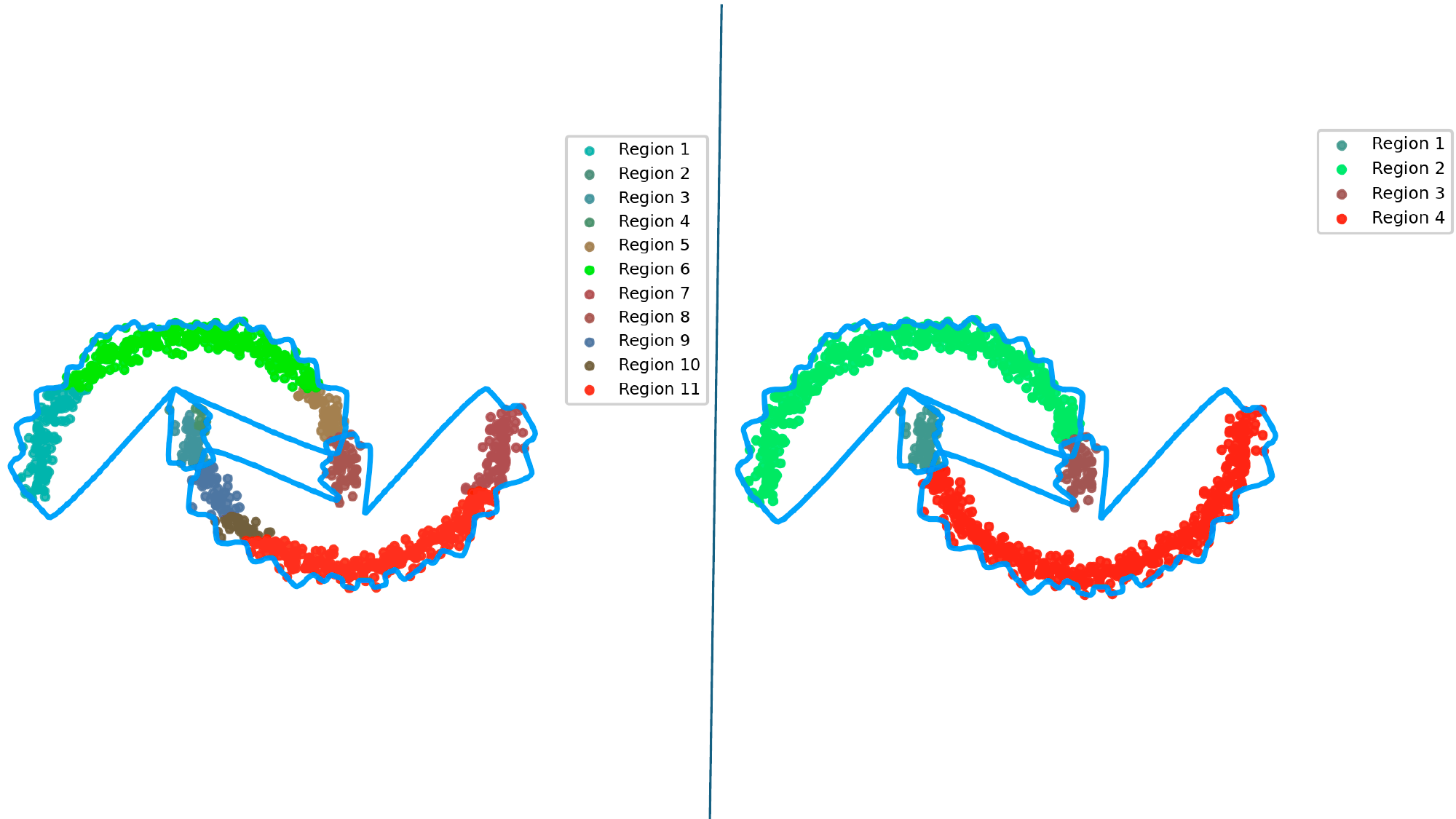}
    \caption{Effect of gradient threshold $\tau$ on the Moons dataset.
    Left ($\tau=0.10$): 11 regions detected. Right ($\tau=0.40$): 4 regions
    detected as minor discontinuities are suppressed. Parameter effects are
    directly observable in the visible silhouette.}
    \label{fig:param}
\end{figure}

At $s=60$, Blobs retained three leaves at all four thresholds. On Cross, the count fell from 54 at $\tau=0.15$ to 12 at 0.25 and two at 0.45. Aggregation yielded 20, seven and five leaves at 0.15, 0.25 and 0.35, respectively. The archived Hospital grid ranged from 47 leaves at 0.15 to eight at 0.45. In a separate Moons run, increasing $\tau$ from 0.10 to 0.40 reduced the count from eleven to four (Fig.~\ref{fig:param}).

Angular resolution also affected the partition. At $\tau=0.25$, increasing $s$ from 20 to 120 gave three, three, four and five leaves on Blobs and six to eight on Aggregation. Cross ranged from 12 to 20 leaves without a monotonic trend. The archived Hospital count rose from five to 32. These Hospital counts can be reproduced by standardizing the two coordinates and omitting singleton child regions, as in an earlier implementation. At $s=60$ and $\tau=0.35$, omitting singletons yields 13 leaves. Retaining them yields the 14-region case in Section~\ref{sec:use_case}.


\begin{figure}[!htbp]
    \centering
    \includegraphics[width=0.85\columnwidth]{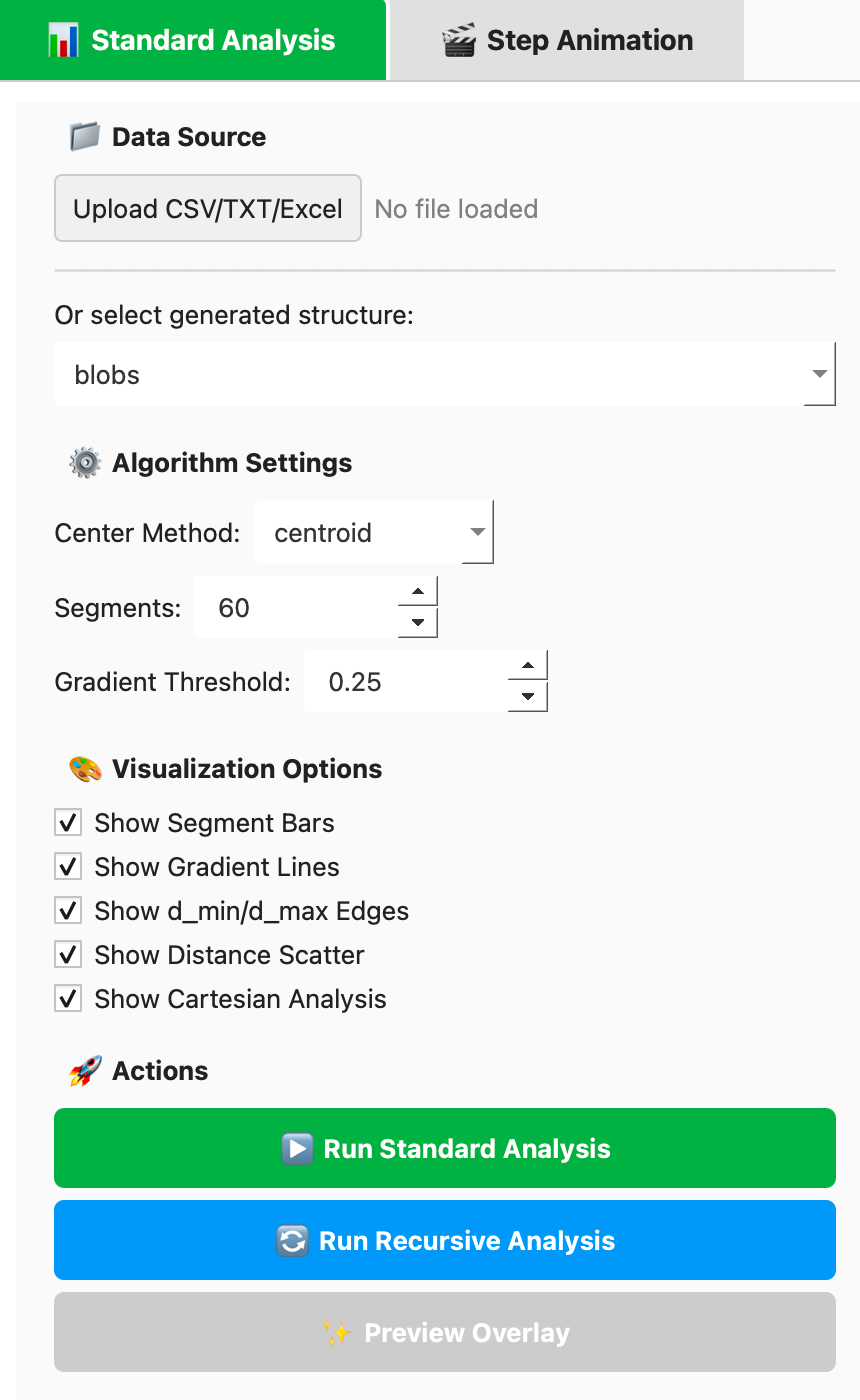}
    \caption{Standard Analysis tab. Users configure the data source, algorithm parameters, and visualization overlays before running the analysis. Results appear in the main canvas to the right (not shown).}
    \label{fig:ui_standard}
\end{figure}

\begin{figure}[!htbp]
    \centering
    \includegraphics[width=0.85\columnwidth]{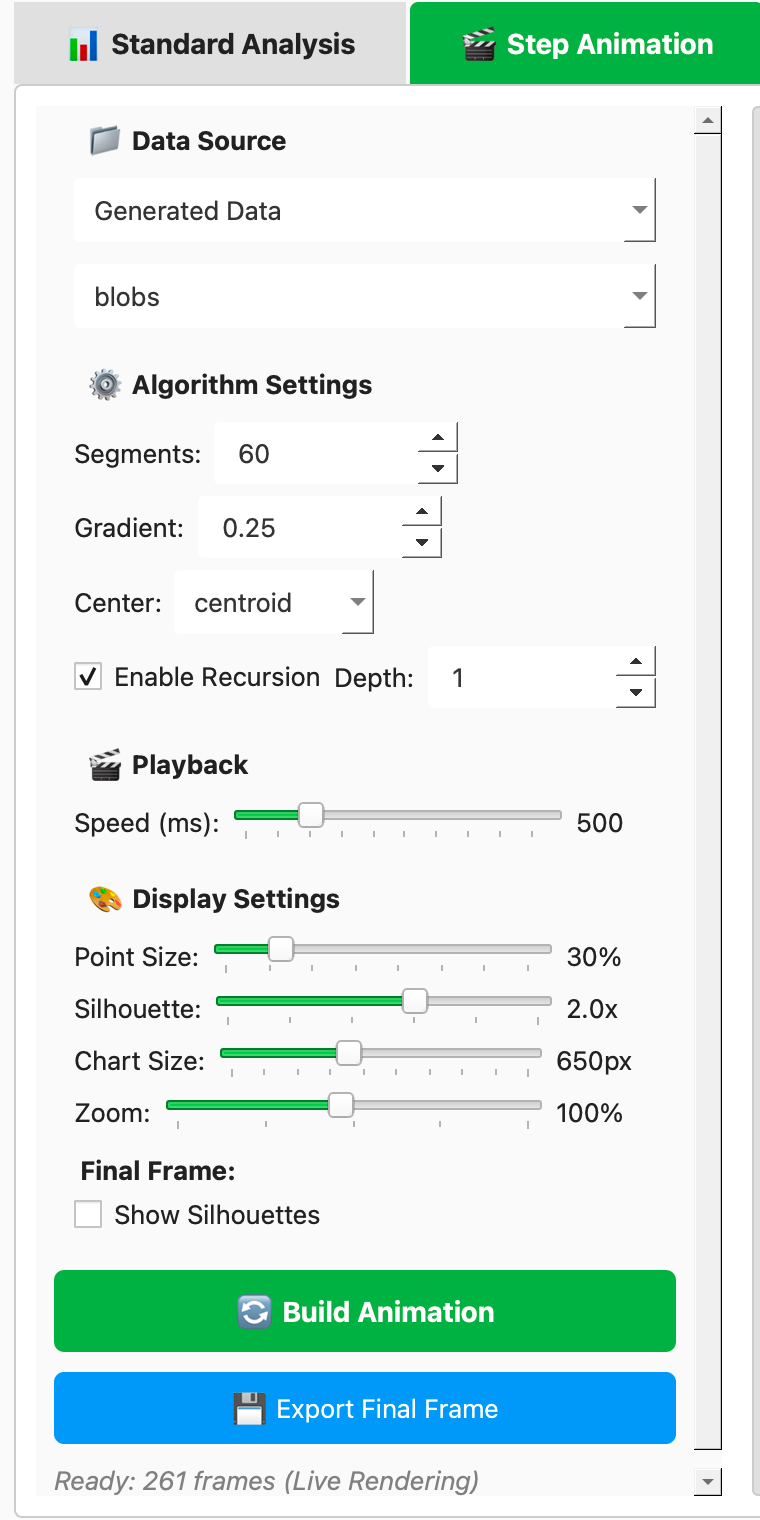}
    \caption{Step Animation tab. Users can configure algorithm parameters and display settings, then build and navigate through the animation frame by frame. The playback speed and visual properties can be adjusted without re-running the analysis.}
    \label{fig:ui_animation}
\end{figure}

\begin{algorithm}[!tb]
\caption{Centroids of occupied angular regions}
\label{alg:dynamic_center}
\small
\raggedright
\textbf{Input}\enspace Point set $\mathcal P$ and sorted boundary angles $\mathcal G$.\\
\textbf{Output}\enspace Each occupied region and its centroid.
\par\smallskip
\begin{algorithmic}
\Procedure{ComputeNewCentroids}{$\mathcal P,\mathcal G$}
  \State $\mathcal R\gets[\,]$
  \State Compute angles $\theta_i$ about the centroid of $\mathcal P$
  \For{each consecutive $g_a,g_b$ in $\mathcal G$, including wraparound}
    \State $w\gets(g_b-g_a)\bmod 2\pi$
    \State $R\gets\{i:(\theta_i-g_a)\bmod 2\pi<w\}$
    \If{$R\neq\emptyset$}
      \State Append $(\mathcal P_R,\operatorname{mean}(\mathcal P_R))$ to $\mathcal R$
    \EndIf
  \EndFor
  \State \Return $\mathcal R$
\EndProcedure
\end{algorithmic}
\end{algorithm}

\section{Implementation}

The Python application uses PyQt6 for interaction and Matplotlib for rendering.\footnote{\url{https://github.com/thevisgroup/v-Means}} Its static and animated views share the same analysis routines. Analysts select two numeric columns from a CSV, text file or spreadsheet, or load a built-in dataset~\cite{pedregosa2011scikit,gionis2007clustering}. The static view displays sector extrema, boundary rays and child partitions in the original coordinate system (Fig.~\ref{fig:ui_standard}). The polar origin can be the centroid or the center of the axis-aligned bounding box.

\begin{figure*}[!htbp]
\centering
\includegraphics[width=1\linewidth]{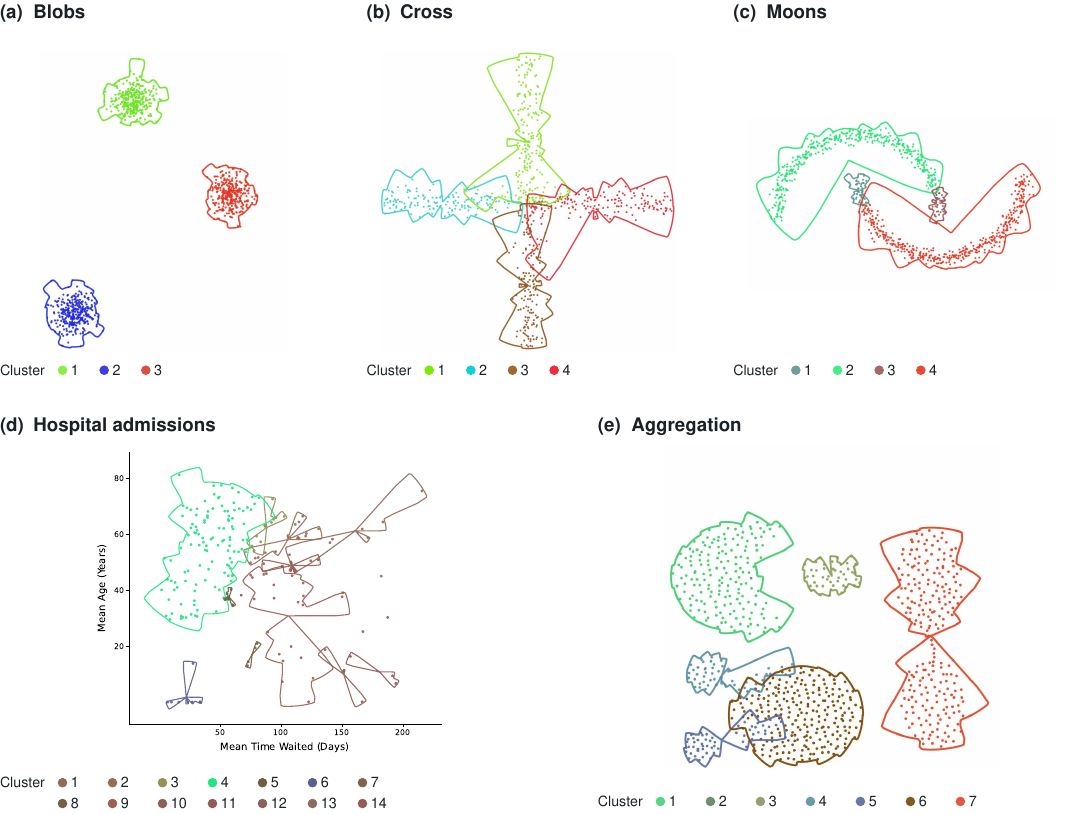}
\caption{Five archived v-Means runs. (a) Blobs produces three clusters, (b) Cross four, and (c) Moons four. (d) Hospital Admissions has 14 leaf regions, the largest containing 119 of the 210 diagnostic categories. (e) Aggregation produces seven clusters. Cluster numbers are local to each panel.}
\label{fig:clustering_results}
\end{figure*}

The animation records the centroid, sector maxima, boundary comparisons and assignments at each visited node (Fig.~\ref{fig:ui_animation}). It computes the frame sequence once and draws individual frames on demand. Child regions at the same depth advance together in the sequence. A non-recursive run with 60 sectors typically produces about 150 frames. Recursive runs can exceed 400. Playback speed changes the display interval. Cluster hue encodes angular position, while saturation and brightness vary with the number of points in the region.

\begin{figure}[!htbp]
    \centering
    \includegraphics[width=0.88\columnwidth]{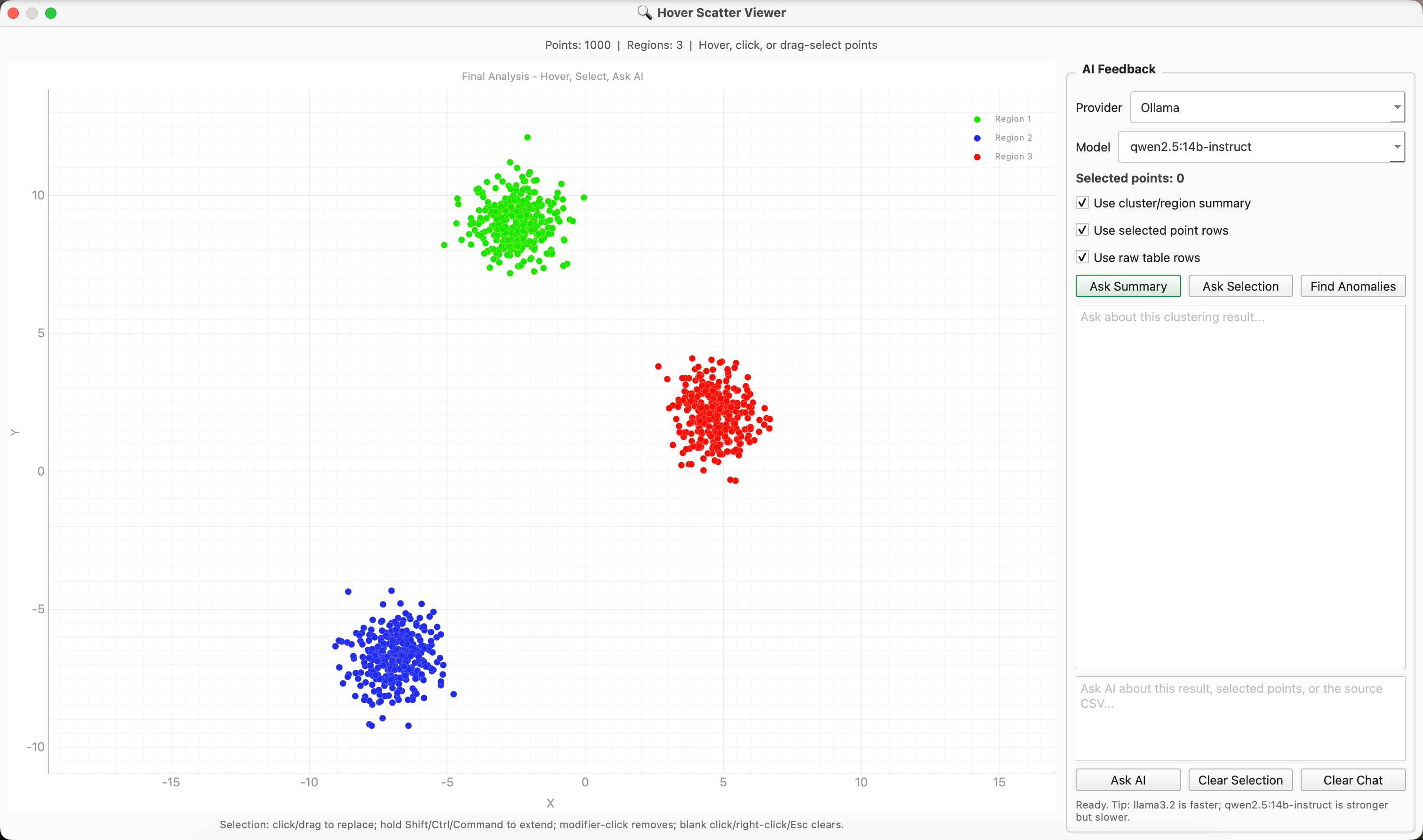}
    \caption{Interactive details-on-demand and AI feedback view. Users can
    inspect the final scatterplot, select individual points or rectangular
    regions, and ask an AI assistant questions grounded in the current dataset,
    cluster summaries, selected rows, source table context, and recent chat
    history.}
    \label{fig:ai_feedback_hover}
\end{figure}

\paragraph{Inspecting selected observations.}
\label{sec:ai_feedback}
Each point in the final partition is linked to its source row. Selecting a point or region exposes its records and distance-based outlier diagnostics (Fig.~\ref{fig:ai_feedback_hover}). An optional language-model panel receives the current settings, region summaries, selected observations and recent dialogue after clustering.

The default model is \texttt{qwen2.5:14b-instruct}~\cite{qwen2024qwen25}, served locally through Ollama~\cite{marcondes2025using}. The application also supports Gemini~\cite{team2023gemini} and GPT~\cite{hurst2024gpt} through their APIs. Sending the full source table to a cloud provider is disabled by default.

\section{Results}

\subsection{Clustering examples}
\label{sec:clustering_results}

The synthetic examples in Fig.~\ref{fig:clustering_results} illustrate how the radial rule partitions different point configurations~\cite{pedregosa2011scikit,gionis2007clustering}. In the illustrated run, Blobs separates into its three generating groups. The four regions on Moons follow the curved structures. An \href{https://youtu.be/2qgAaBXsx4g}{animation} shows how the boundaries form.

\subsection{Hospital admissions}
\label{sec:use_case}

\begin{figure*}[!htbp]
    \centering
    \includegraphics[width=0.96\textwidth]
{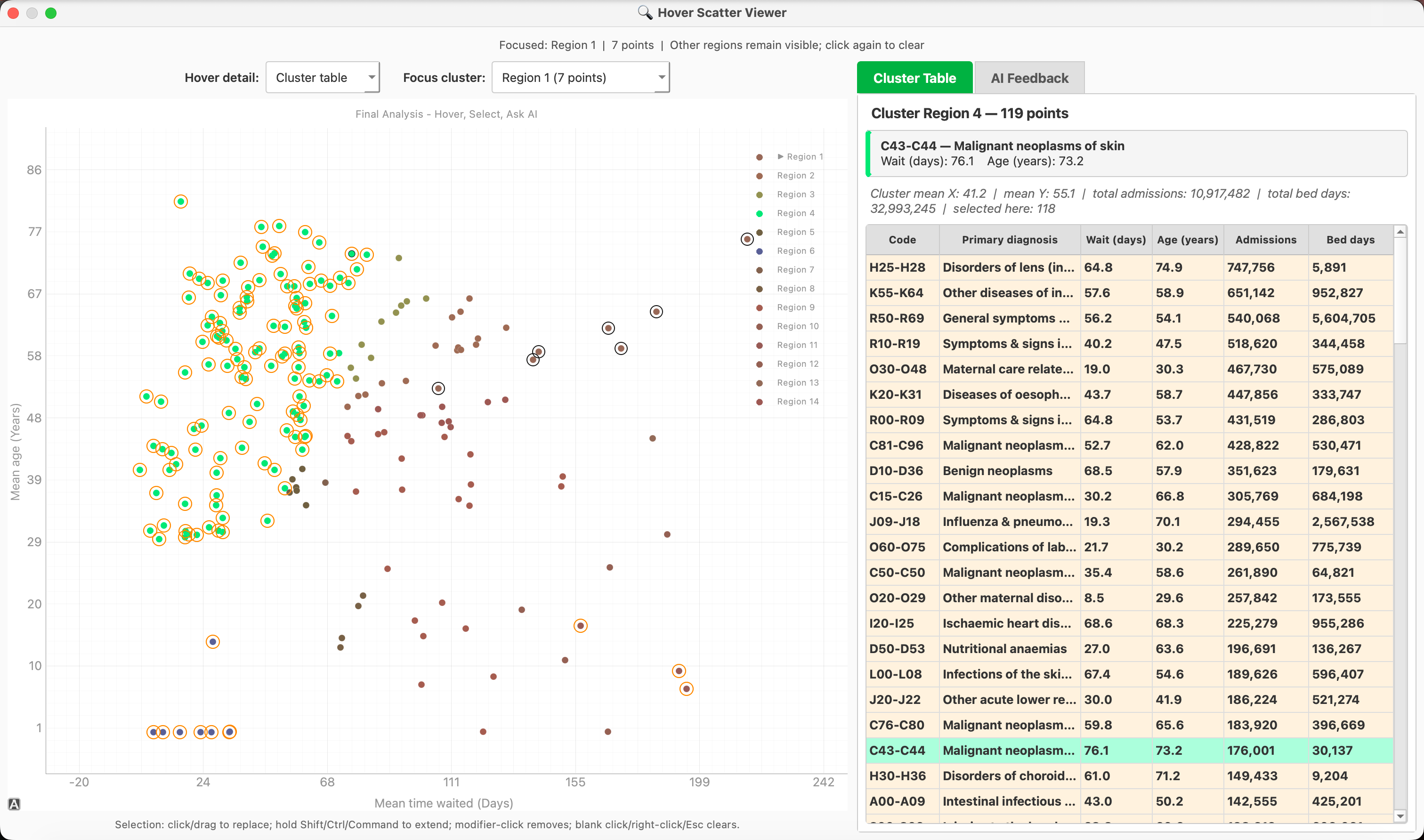}
    \caption{Interactive exploration of the 14 leaf regions identified
    in the NHS Hospital Admissions dataset. The horizontal axis
    reports Mean Time Waited in days and the vertical axis reports Mean
    Age in years. Mouse-over details show the selected diagnostic-category
    record, its region assignment, the number of records in that region,
    and additional examples from the same region. Region highlighting can
    outline all points assigned to a selected region while retaining the
    remaining regions as visual context.}
    \label{fig:hospital_interactive_details}
\end{figure*}

We plotted mean waiting time against mean age for 210 primary diagnosis categories in NHS England's Hospital Episode Statistics for 2023/24~\cite{nhsdiagnosis2024}. We standardized each variable to zero mean and unit population variance, used 60 sectors about the centroid, and allowed one child level. At $\tau=0.35$, the partition contains 14 regions (Figs.~\ref{fig:clustering_results}d and~\ref{fig:hospital_interactive_details}). Region~4 contains 119 categories, with unweighted means across categories of 41.2 days and 55.1 years. Seven of the eight categories in Region~6 concern the perinatal period.

At $\tau=0.30$, Region~4 splits into groups of 74 and 45 categories. At $\tau=0.40$, its members remain together and ten further categories join them. Clustering the original measurements at $\tau=0.35$ yields three leaves, with an adjusted Rand index of 0.609 relative to the standardized partition.

\subsection{Classroom questionnaire}
\label{sec:study_design}

Following the repeated-video design of McNabb et al.~\cite{mcnabb2018size}, we asked a university computer science class to watch four \href{https://youtu.be/eXTI8PJYUKE}{recorded animations} in a fixed order: Blobs, Cross, Aggregation and Hospital Admissions. Each used 60 sectors. The threshold ratios inferred from the rounded on-screen values were approximately 0.25, 0.30, 0.30 and 0.35, respectively. The \href{https://osf.io/ubkry}{questionnaire} allowed up to 30 minutes and asked about cluster counts, recognition of operations, and perceived understanding after each video. A final set of questions addressed all four recordings.

The 53 completed submissions contain 47 distinct self-entered identifiers, six of which appear twice. The number of distinct respondents is therefore uncertain. Of the submissions, 48 reported an age of 18--34, and 27 reported beginner and 26 intermediate experience with data visualization. We report 53 post-study responses and 212 video-level responses per closed item. Appendix~\ref{app:study} gives the question key and denominators.

\begin{figure*}[!htbp]
\centering
\includegraphics[width=1\linewidth]{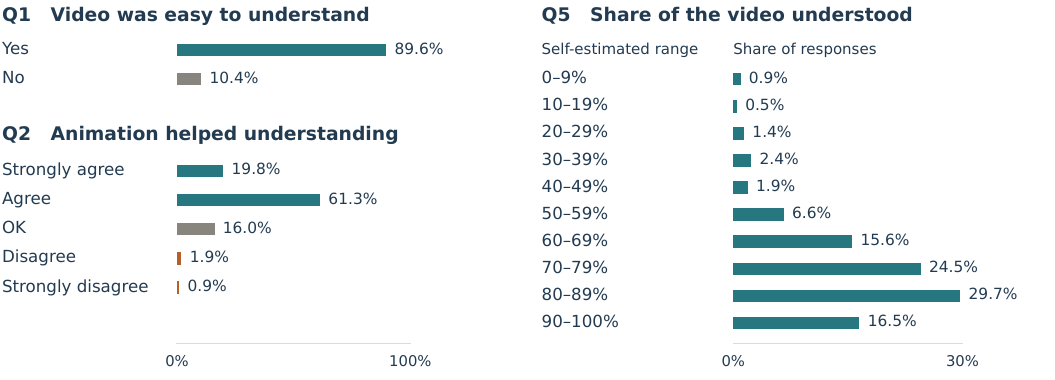}
\caption{Self-assessment after the four videos, pooled over 212 video-level responses. For Q1 (upper left), 90\% reported that the video was easy to understand. For Q2 (lower left), 81\% agreed or strongly agreed that the animation helped them understand clustering. Q5 (right) shows the distribution of self-estimated comprehension, with a mean of 72\%.}
\label{fig:study_clarity}
\end{figure*}

\begin{figure*}[!htbp]
\centering
\includegraphics[width=1\linewidth]{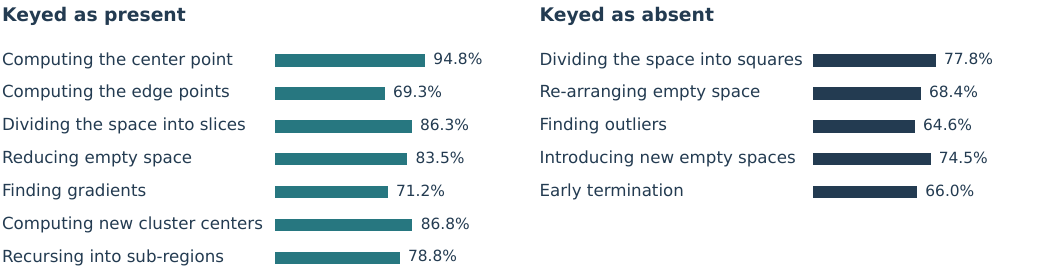}
\caption{Percentage of 212 video-level responses matching the questionnaire key for each of the 12 scored Q6 operations. Selecting an operation matched the key for those classed as present (left). Leaving it unselected matched the key for those classed as absent (right).}
\label{fig:study_comp}
\end{figure*}

\subsection{Questionnaire results}
\label{sec:study_results}

\begin{figure*}[!htbp]
\centering
\includegraphics[width=1\linewidth]{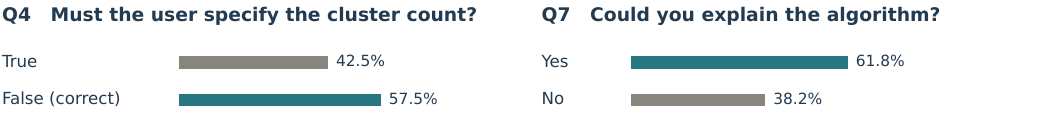}
\caption{Understanding the role of $k$ and self-reported ability to explain the algorithm (212 video-level responses). On Q4, 58\% correctly answered that the user need not supply $k$. On Q7, 62\% reported that they could explain how the algorithm works to someone else.}
\label{fig:study_explain}
\end{figure*}

Perceived helpfulness and recognition of the rule for determining $k$ differed within the same submissions (Figs.~\ref{fig:study_clarity} and~\ref{fig:study_explain}). Of 172 video-level responses that rated the animation helpful, 68 incorrectly indicated that the user must specify $k$. Overall, 122 of 212 responses answered that item correctly. Keeping only the earliest submission per identifier gave 151/188 positive helpfulness ratings and 106/188 correct answers about $k$. Keeping the latest submission gave 151/188 and 110/188, respectively. On the twelve scored operations, 1,955 of 2,544 selections or omissions agreed with the study key (Fig.~\ref{fig:study_comp}).

The displayed cluster count was selected in 50 of 53 submissions for Blobs, 21 for Cross, and 18 for Aggregation (Table~\ref{tab:study_summary}). For Cross, 19 submissions selected four, the number of prominent arms, whereas the recording showed eight regions. The Hospital Admissions recording showed thirteen regions, and the numerical response options stopped at nine. Fifteen submissions selected \emph{I couldn't tell}. We excluded that item from the count-recognition comparison. The interactive hospital example uses the fourteen-region partition described in Section~\ref{sec:use_case}.

\begin{figure*}[!htbp]
\centering
\includegraphics[width=1\linewidth]{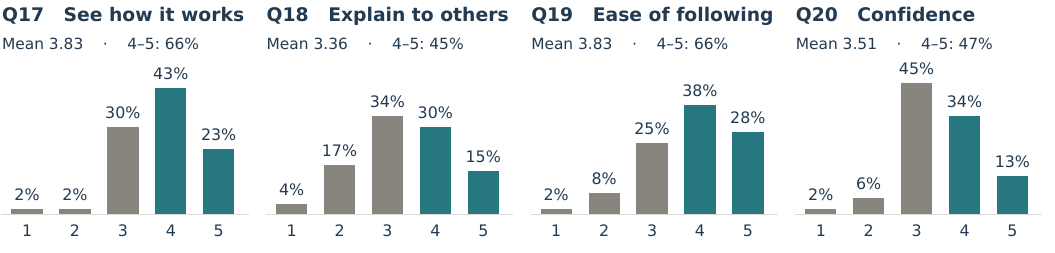}
\caption{Ratings after all four videos. For each item, the bars show the percentage of 53 submissions at each of the five response levels. The annotation gives the mean rating and the percentage selecting 4 or 5.}
\label{fig:study_overall}
\end{figure*}

After all four videos, 35 of 53 submissions gave a rating of 4 or 5 for seeing how the algorithm worked, compared with 24 for the ability to explain it to someone else (Fig.~\ref{fig:study_overall}). The questionnaire measured self-assessment and recognition under a single viewing condition. It did not ask respondents to explain a particular split or predict one on an unfamiliar scatterplot.

\paragraph{Written responses.}\label{sec:participant_feedback}
Across 583 open-ended response opportunities, 300 contained an entry and 290 contained text beyond \emph{NA}. Comments identified difficulty distinguishing boundary colors and uncertainty about when recursion stops. One submission requested the threshold value and the reason for each split.

\subsection{Vision--language model responses}
\label{sec:vlm_evaluation}

We examined questionnaire responses from three runs each of Qwen3-VL-8B~\cite{bai2025qwen3}, Qwen3.5-9B~\cite{qwen2026qwen35}, MiniCPM-V-4.5~\cite{yu2025minicpm} and InternVL3.5-38B~\cite{wang2025internvl3}. The twelve sessions provided 48 video-level responses scored with the classroom key (Table~\ref{tab:human_vlm_comparison}). All 48 correctly indicated that the user need not specify $k$, and the mean step-recognition score was 11.6 of 12. The archived sessions lack a text-only control and records of the visual input delivered to each session. These scores therefore leave the contribution of the images unresolved.

\begin{table*}[!htbp]
\centering
\caption{Descriptive comparison between the human-participant study and
the VLM-as-participant evaluation. Human video-level results pool 212
responses, while human post-study ratings use $n=53$. VLM video-level
results pool 48 responses from 12 model sessions, while VLM post-study
ratings use $n=12$. Q6 is scored over the same 12 items for both groups.
The VLM results are descriptive and do not constitute an inferential
comparison with the human participants.}
\label{tab:human_vlm_comparison}
\footnotesize
\setlength{\tabcolsep}{4pt}
\renewcommand{\arraystretch}{1.08}
\begin{tabularx}{\linewidth}{@{}l>{\raggedright\arraybackslash}p{.34\linewidth}>{\raggedright\arraybackslash}p{.255\linewidth}>{\raggedright\arraybackslash}X@{}}
\toprule
\textbf{Item} & \textbf{Measure} &
\textbf{Human participants} & \textbf{VLM sessions} \\
\midrule
\multicolumn{4}{@{}l}{\itshape After each video} \\
Q1 & Video content rated easy to understand &
90\% Yes & 100\% Yes \\

Q2 & Animation helped explain the clustering process &
81\% Agree or Strongly agree &
100\% Agree or Strongly agree \\

Q3 & Response matching the original key (Hospital key: unable to tell) &
Blobs 94\%; Cross 40\%; Aggregation 34\%; Hospital 28\% &
Blobs 100\%; Cross 100\%; Aggregation 83.3\%; Hospital 8.3\% \\

Q4 & Correctly recognised that the user does not specify $k$ &
58\% & 100\% \\

Q5 & Mean reported percentage of content understood &
72\% & 92.0\% ($SD=3.2$) \\

Q6 & Mean step-identification score &
9.2/12 (77\%) & 11.6/12 (96.7\%) \\

Q7 & Reported ability to explain the algorithm &
62\% Yes & 100\% Yes \\

\addlinespace[3pt]
\multicolumn{4}{@{}l}{\itshape After all four videos} \\
Q17 & Mean rating: seeing how the algorithm works &
3.8/5 & 4.7/5 \\

Q18 & Mean rating: ability to explain the algorithm &
3.4/5 & 4.7/5 \\

Q19 & Mean rating: animation easy to follow &
3.8/5 & 4.5/5 \\

Q20 & Mean confidence in understanding &
3.5/5 & 4.6/5 \\
\bottomrule
\end{tabularx}
\end{table*}

In a separate probe using six synthetic split diagrams, the \texttt{gpt-6.2-sol} endpoint with medium reasoning returned responses under both image and text-only conditions for five diagrams. All five image responses and three of the five text-only responses were correct. The remaining image request was rate-limited. Appendix~\ref{app:diagram-probe} reports the item-level results.

\section{Experiments on Threshold and Observation Sensitivity}
\label{sec:extended_sensitivity}

Cluster counts can conceal changes in membership. We examined how the partition changes when the threshold varies or a single observation is removed.

\subsection{Locating changes between sampled thresholds}

For fixed coordinates, angular grid, center rule and recursion depth, let $R>0$ be the root radius. At each visited edge $e$, let $q_e$ be the absolute difference between adjacent sector maxima divided by $R$. The algorithm draws a boundary if $\tau<q_e$. The thresholds that preserve every recorded decision form the interval $[L,U)$, where $L$ is the largest $q_e$ among edges without a boundary (zero if none) and $U$ is the smallest $q_e$ among edges with a boundary (infinity if none). If $R=0$, all differences vanish and every nonnegative threshold gives the same partition.

Within this interval the root assigns the same observations to each child. Applying the same argument recursively preserves the entire trace. Rebuilding at each finite upper endpoint captures decisions in newly reached children. The implementation locates the first binary64 threshold whose rounded product with $R$ reaches the measured difference.

\begin{figure}[!htbp]
    \centering
    \includegraphics[width=\linewidth]{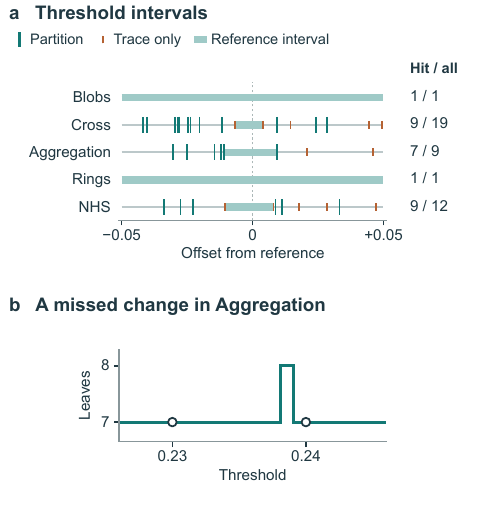}
    \caption{Threshold intervals at one child level. (a) Each row spans the tested band relative to its reference (0.35 for NHS and 0.25 elsewhere). Long teal ticks mark changes in leaf membership; short rust ticks mark changes confined to the execution trace. The highlighted interval contains the reference. Hit / all gives the number of intervals visited by a 0.01 grid out of the total. (b) On Aggregation, both grid samples at 0.23 and 0.24 (open circles) yield seven leaves. Between them the count briefly rises to eight.}
    \label{fig:ext_threshold_path}
\end{figure}

Across 32 settings, including root-only runs and runs with one or two child levels, 152 rebuilds inside the predicted intervals preserved both the comparisons and the memberships. All 56 rebuilds just outside a finite bound changed the limiting comparison. In 23 of these rebuilds, the final partition still agreed. Figure~\ref{fig:ext_threshold_path} shows five inputs at 60 sectors and one child level. Eleven evenly spaced thresholds visited 27 of their 42 intervals. On Cross, they recovered six of 14 distinct partitions. On Aggregation, increasing $\tau$ past about 0.238111 removed a root boundary between groups of 45 and 170 points. The new parent split into three leaves containing 169, one and 45 points. Thus the total rose from seven leaves to eight even though a root G-line disappeared.

\subsection{Finding the nearest split or reunion}

We store the leaf label of each observation at each interval. Starting from the reference interval, we scan in both directions for the first interval in which the two labels change from equal to unequal or vice versa. Below the reference, an excluded upper endpoint is replaced by its binary64 predecessor. For $n$ observations and $K$ intervals, the index stores $nK$ labels and answers a pair query in at most $K$ comparisons.

We used the centroid, 60 sectors and one child level. The reference was 0.25 in $[0.20,0.30]$, except for the standardized hospital data, where it was 0.35 in $[0.30,0.40]$. We also used all observations and the first two supplied features of Iris, Wine and Wisconsin Diagnostic Breast Cancer from scikit-learn~\cite{pedregosa2011scikit}. These features were sepal length and width, alcohol and malic acid, and mean radius and texture, respectively. We standardized each of these three projections columnwise and omitted the class labels. Table~\ref{tab:ext_pair} counts unordered pairs whose relationship differed from its reference value somewhere in the band.

\begin{table}[!htbp]
\centering
\caption{Threshold intervals ($K$) and pairs that change between sharing a leaf and occupying separate leaves. The last column counts changing pairs missed by a uniform grid with step 0.01.}
\label{tab:ext_pair}
\small
\setlength{\tabcolsep}{2pt}
\renewcommand{\arraystretch}{1.09}
\begin{tabular*}{\linewidth}{@{}l@{\extracolsep{\fill}}rrrr@{}}
\toprule
Input & Rows & $K$ & \shortstack[r]{Changing\\pairs} & Missed \\
\midrule
Blobs        & 1,000 &  1 &      0 & 0 \\
Cross        & 1,000 & 19 & 55,939 & 0 \\
Aggregation  &   788 &  9 & 36,019 & 0 \\
Rings        & 1,000 &  1 &      0 & 0 \\
Hospital     &   210 & 12 &  4,702 & 0 \\
\addlinespace[2pt]
Iris         &   150 & 24 &    672 & 0 \\
Wine         &   178 & 30 &  1,684 & 1 \\
Wisconsin    &   569 & 25 & 19,095 & 35 \\
\bottomrule
\end{tabular*}
\end{table}

\begin{figure*}[!htbp]
    \centering
    \includegraphics[width=.90\linewidth]{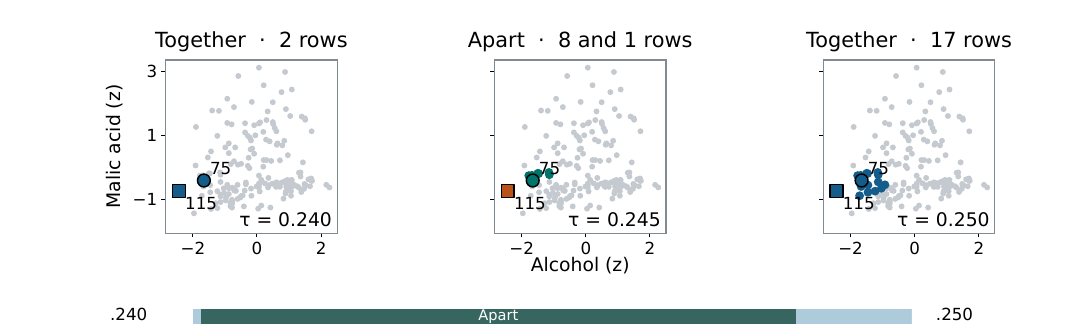}
    \caption{A separation missed by the 0.01 grid. Wine rows 75 (circle) and 115 (square) share a two-row leaf at 0.24, occupy different leaves at 0.245, and share a 17-row leaf at 0.25. Colored points show the leaves containing the selected samples on the same standardized axes. The strip shows the separation interval to scale.}
    \label{fig:ext_wine_pair}
\par\medskip

    \includegraphics[width=.93\linewidth]{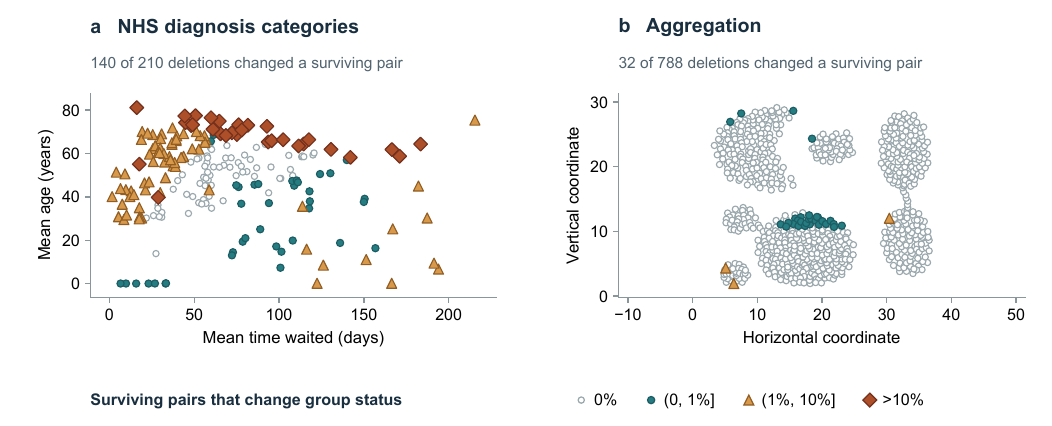}
    \caption{Effect of deleting one observation on the grouping of surviving pairs. Each mark locates the deleted observation. Open circles indicate that every surviving pair retained its same-leaf status. Filled circles, triangles and diamonds indicate increasing fractions of affected pairs. (a) Hospital observations are displayed in original units and clustered on standardized coordinates. (b) The Aggregation panel uses equal axis scales.}
    \label{fig:ext_row_influence}
\end{figure*}

\begin{figure}[!htbp]
\centering
\includegraphics[width=\linewidth]{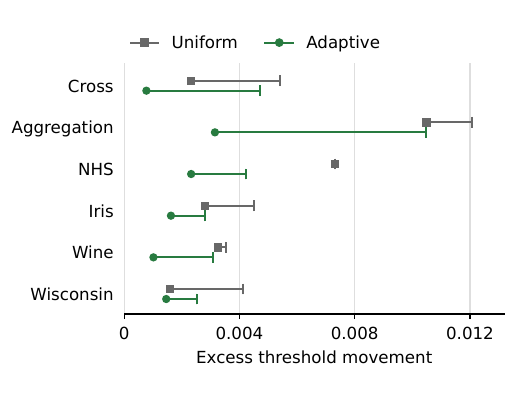}
\caption{Excess threshold movement among pairs that changed membership. Squares and circles mark medians for uniform and adaptive sampling at equal execution budgets. Each line ends at the 90th percentile. Blobs and rings had no changing pairs.}
\label{fig:sampler_long}
\end{figure}

Of 2,019,047 pairs, 118,111 changed their relationship within the tested bands. Each sampler received the same $K$ executions as the interval walk, including the reference. We set $K$ after enumerating the intervals. Uniform sampling spaced the remaining thresholds evenly. Adaptive sampling tested the endpoints and bisected gaps, prioritizing those with different endpoint partitions. Both samplers found all changing pairs. Uniform and adaptive sampling came within 0.001 of the minimum threshold movement for 10.4\% and 26.7\% of changing pairs, respectively. At a tolerance of 0.005, coverage rose to 60.1\% and 92.0\% (Fig.~\ref{fig:sampler_long}). These proportions describe the tested inputs; pairs that share an observation are dependent.

The fixed grid with step 0.01 missed one Wine pair and 35 Wisconsin pairs. Wine rows 75 and 115 were apart only in the interval from about 0.240124 up to 0.248374 (Fig.~\ref{fig:ext_wine_pair}). A separate search allowed to spend its full budget on one prespecified pair came much closer to the nearest reversal. Combining exploration and bisection on one pair each from Cross, Hospital and Wine gave excess movements below 0.00015 on all three. The interval search can reuse the same index for other pairs. On an Apple M3 Pro with one numerical thread, the eight one-level indices took 2.4--286\,ms to build (range of five-run medians). Batches of 1,024 queries took 2.7--4.4\,$\mu$s per pair after construction, excluding rendering and file access. Independent reconstruction from the coordinates matched the recorded comparisons and leaf memberships at 433 tested thresholds.

\subsection{Removing one observation}

We removed each observation in turn from Blobs, Cross, Aggregation, rings and Hospital, giving 3,998 runs. We kept the reference threshold fixed, recomputed the centroids and radii, and compared the surviving pairs with their memberships before deletion. Hospital coordinates retained their full-data standardization. At least one surviving pair changed its relationship in 832 of 1,000 Cross runs, 140 of 210 hospital runs and 32 of 788 Aggregation runs. Every deletion on Blobs and rings preserved the surviving pairs' relationships.

On Aggregation, deleting the point $(30.4,12.05)$ preserved the root memberships of all surviving points. In one child, the difference between sectors 19 and 20 now exceeded the threshold. Its 231 points split into groups of 104 and 127, changing $104\times127=13{,}208$ pair relationships (Fig.~\ref{fig:ext_row_influence}). To distinguish the effects of shifting the center and removing a sector maximum, we repeated the hospital root comparisons about the original centroid while still recomputing the maxima and radius. Of the 155 hospital observations that supplied no original sector maximum, deleting 61 changed the selected root edges when the center was recomputed. All 155 retained the original edges when the center was fixed. The sensitivity of these runs therefore depended on observations inside the silhouette as well as those on its outline.

\subsection{Agreement with reference groups}
We used the adjusted Rand index (ARI)~\cite{hubert1985comparing} to compare point assignments with reference groups (Table~\ref{tab:reference_ari}). All three methods received the same coordinates. We ran v-Means at its release defaults and used scikit-learn for the two baselines~\cite{pedregosa2011scikit}. We gave $k$-means the reference group count and used ten initializations. DBSCAN required at least five points in a core neighborhood, including the point itself. We set its radius to the 95th percentile of the distances from each point to its fourth nearest neighbor, and assigned all noise points a common label when calculating ARI.

\begin{table}[!htbp]
\centering
\caption{Agreement with reference groups (ARI). For Blobs, Moons and rings we report the median over 11 seeds (0--9 and 42), each with 1,000 points. Compound is one fixed 399-point artificial benchmark with six supplied labels.}
\label{tab:reference_ari}
\small
\setlength{\tabcolsep}{2pt}
\renewcommand{\arraystretch}{1.09}
\begin{tabular*}{\linewidth}{@{}l@{\extracolsep{\fill}}rrr@{}}
\toprule
Input & v-Means & \shortstack[r]{$k$-means\\(given $k$)} & DBSCAN\\
\midrule
Blobs & 0.848 & 1.000 & 0.959\\
Moons & 0.793 & 0.247 & 0.976\\
Concentric rings & 0.000 & $-0.001$ & 0.976\\
Compound & 0.743 & 0.538 & 0.740\\
\bottomrule
\end{tabular*}
\end{table}

All 11 Moons inputs produced four leaves. On Blobs, the generated centers and samples varied across seeds, and v-Means returned between three and eleven leaves. On Compound, its six leaves matched the reference count. Membership differed, with an ARI of 0.743. Appendix~\ref{app:compute} summarizes the additional runs. The attached data include the results for each seed and the DBSCAN noise counts.

\paragraph{Orientation of the angular grid.}
We rotated each of three fixed inputs about its centroid in one-degree steps from $0^\circ$ to $12^\circ$. Distances between points were unchanged. Blobs retained its three groups throughout. On Aggregation, rotating by $3^\circ$ preserved the total of seven leaves, but 169 of 788 points changed labels after one-to-one matching of the leaves to maximize agreement. The ARI was 0.744. Cross produced 12--17 leaves over the sampled angles. At $12^\circ$, both the parent and child angular grids realigned on all three inputs and the original partitions returned.

\paragraph{Cost of producing the animation.}
On an Apple M3 Pro using one numerical thread, median frame-construction time rose from 6.85\,ms for 1,000 Blobs observations to 485\,ms for 100,000 (five fresh processes per size, seed 42). At 100,000 points, median peak process memory was 1,023\,MiB. Appendix~\ref{app:timing} reports construction and rendering times separately.
\section{Discussion and limitations}
The sector maximum determines which observations can explain a boundary. A point near the interior of a group has no direct effect on that maximum, but removing it can shift the centroid and change which sector contains a distant point. This distinction accounts for changes observed in the deletion experiments. Conversely, concentric groups can share the same radial outline, leaving the algorithm without a boundary between them.

The nearest threshold reported for a pair is conditional on the projection, coordinate scaling, orientation, center rule, recursion depth and search band. A rotation preserves pairwise distances but can move observations between sectors. Consequently, agreement in the total number of leaves does not establish agreement in their memberships.

The classroom questionnaire measured recognition and perceived clarity for four videos shown in a fixed order. It included neither a static comparison condition nor a task requiring viewers to predict a split on a new scatterplot. The model responses likewise depend on the diagrams, prompts and model settings. Whether tracing the limiting comparison helps analysts predict a split on unfamiliar data remains open.

\section{Conclusion}
v-Means makes a split traceable to a comparison between adjacent sectors. Recording the range of thresholds that preserves each comparison extends that explanation to pairs of observations: it identifies where a selected pair first separates or rejoins, including brief separations between two sampled thresholds that yield the same pair membership.

\paragraph{Acknowledgements.} We thank the classroom participants for their feedback. We used OpenAI Codex to assist with drafting and checking the computational analyses, tests and manuscript revisions.

\bibliographystyle{abbrv-doi-hyperref}

\bibliography{references}

\clearpage
\appendix
\newcommand{\appendixentry}[1]{%
  \noindent\hyperref[#1]{\textcolor{black}{\ref*{#1}.\enspace\nameref*{#1}}}%
  \hfill\hyperref[#1]{\textcolor[rgb]{0.08,0.20,0.40}{\pageref*{#1}}}\par}
\twocolumn[{%
\begin{minipage}{\textwidth}\rmfamily
\phantomsection\pdfbookmark[1]{APPENDIX}{supplementstart}
{\centering\bfseries\fontsize{10}{12}\selectfont
v-Means: A Visible and Explainable Clustering Algorithm\par}
\vspace{3pt}\hrule height .6pt\relax\vspace{10pt}
{\raggedright\bfseries\fontsize{19}{22}\selectfont APPENDIX\par}
\vspace{6pt}
{\raggedright\bfseries\fontsize{12}{14}\selectfont Contents\par}
\vspace{3pt}
\begin{minipage}{.94\linewidth}\fontsize{10}{13}\selectfont
\appendixentry{app:compute}
\appendixentry{app:study}
\appendixentry{app:diagram-probe}
\appendixentry{app:reproduce}
\appendixentry{app:grids}
\end{minipage}\par\vspace{7pt}
{\footnotesize Data, code and the offline viewer are available as ancillary files (see Appendix~\ref{app:reproduce}).\par}
\end{minipage}\par\vspace{10pt}
}]
\section{Computational validation}
\label{app:compute}

\subsection{Decision trace reconstruction}
\label{app:trace}
We independently reconstructed sector comparisons and leaf assignments from the input coordinates. Eight fixed point sets at three thresholds and three constructed cases gave 27 runs for each implementation. The four adjacent differences in the equality case equalled the threshold and produced no boundary. In the point-on-ray case the public release~\cite{vmeansrelease} assigned two points four times in total. With two sectors it returned one leaf where the reconstruction gave two. The patched implementation matched the reconstructed memberships in all 27 runs.

The parameter-grid check comprised 80 runs at four threshold ratios (0.15, 0.25, 0.35, 0.45) and four sector counts (20, 60, 100, 120). Inputs were Blobs, Cross, Aggregation~\cite{gionis2007clustering} and hospital coordinates in original and standardized units~\cite{nhsdiagnosis2024}. The checksum includes ordered point assignments, region count and ordered centroids at full precision.

\subsection{Threshold intervals and single-row deletions}
\label{app:threshold}
Across 60 settings on five inputs and two constructed controls, 406 probes tested the predicted interval bounds. This count includes distinct depth settings that produced identical executions. All 296 interior probes preserved the trace and partition. All 110 probes just outside a finite endpoint changed its limiting comparison, although 42 preserved the partition. At 17 of the 110 finite endpoints, direct binary64 division of the measured difference by the root radius gave a different threshold from the one found using the implemented rounded comparison.

Adjacent trace intervals can yield the same partition (Table~\ref{tab:app_paths}). The deletion experiment held the reference threshold fixed and preserved the order of surviving rows.

\begin{table}[!hb]
\centering\small
\caption{Threshold paths and single-row deletions. Hit counts intervals visited by a grid of spacing 0.01. The deletion columns show the range of leaf counts and the maximum number of surviving pairs whose same-leaf status changed in one run.}
\label{tab:app_paths}
\setlength{\tabcolsep}{3pt}
\begin{tabular*}{\linewidth}{@{}l@{\extracolsep{\fill}}rrrrr@{}}
\toprule
& \multicolumn{3}{c}{Threshold path} & \multicolumn{2}{c}{Deletion} \\
\cmidrule(lr){2-4}\cmidrule(l){5-6}
Input & Intervals & Hit & Partitions & Leaves & Pairs \\
\midrule
Blobs & 1 & 1 & 1 & 3 & 0 \\
Cross & 19 & 9 & 14 & 10--16 & 11,286 \\
Aggregation & 9 & 7 & 7 & 6--8 & 13,208 \\
Rings & 1 & 1 & 1 & 1 & 0 \\
Hospital & 12 & 9 & 7 & 9--16 & 4,108 \\
\bottomrule
\end{tabular*}
\end{table}

\paragraph{Coordinate scaling and agreement with reference groups.}
For 210 hospital diagnosis categories~\cite{nhsdiagnosis2024}, standardized coordinates yielded 17, 14 and 11 leaves at threshold ratios of 0.30, 0.35 and 0.40. Relative to the standardized partition at 0.35, adjusted Rand indices (ARI)~\cite{hubert1985comparing} were 0.606, 1.000 and 0.879. In original units the counts were five, three and one, with ARIs of 0.675, 0.609 and 0.000. Across 13 rotations of each geometric input, the lowest ARI relative to the unrotated partition was 0.733 at $5^\circ$ for Cross and 0.744 at $3^\circ$ for Aggregation. Blobs retained an ARI of 1 throughout.

We applied three methods to 34 labelled point sets (102 runs) using scikit-learn generators and baselines~\cite{pedregosa2011scikit}. Across 11 Blobs seeds, ARIs ranged from 0.565 to 1.000 for v-Means, 0.619 to 1.000 for $k$-means with the reference cluster count, and just below zero to 0.970 for DBSCAN. On Moons the respective ranges were 0.781--0.802, 0.239--0.257 and 0.735--0.982. All observations classified as noise by DBSCAN received the same label for scoring.

\subsection{Threshold resolution for individual pairs}
\label{app:pairs}
Exhaustive traversal of the two-dimensional Wine projection~\cite{pedregosa2011scikit,uciWine} found 30 intervals and 25 distinct partitions. At the same execution budget, uniform sampling visited 18 intervals and 16 partitions, and adaptive sampling visited 19 and 17. The 0.01 grid visited ten intervals and ten partitions. Pair reversals can therefore be detected across a subset of the partitions.

With the full sampling budget allocated to a single pair, the final brackets contained the exact nearest reversal for Cross rows 2 and 25, hospital rows 4 and 196, and Wine rows 75 and 115. The respective bracket widths were $2.44\times10^{-5}$, $3.91\times10^{-4}$ and $3.81\times10^{-7}$. Sampled threshold displacements exceeded the minima by $9.19\times10^{-6}$, $1.44\times10^{-4}$ and $2.28\times10^{-7}$. Blobs rows 0 and 1 retained their relationship throughout the band. Row indices start at zero.

\subsection{Execution and display costs}
\label{app:timing}
\begin{figure}[H]
\centering
\includegraphics[width=.96\linewidth]{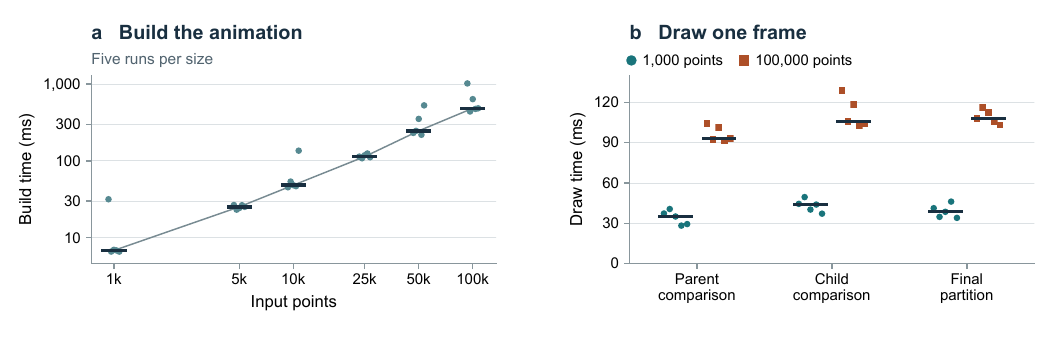}
\caption{Building the animation and drawing a single frame on the Blobs input (seed 42). (a) Each point represents one fresh process. The line connects median build times across six input sizes; both axes are logarithmic. (b) Each symbol is a draw of the indicated frame with 1,000 or 100,000 input points. Horizontal bars give the median of five runs. Symbols are offset horizontally to show overlapping observations. Both benchmarks used an Apple M3 Pro and one numerical thread.}
\label{fig:appendix_frame_cost}
\end{figure}

We timed animation construction separately from drawing individual frames (Fig.~\ref{fig:appendix_frame_cost}, Table~\ref{tab:app_build}).
At 1,000 points, median draw times were 35.1\,ms for a parent comparison, 44.0\,ms for a child comparison and 38.6\,ms for the final partition. At 100,000 points the corresponding times were 93.2, 105.9 and 108.1\,ms. These timings cover Matplotlib figure creation and rendering with Agg at $650\times650$ pixels and 150\,dpi, excluding Qt display and file encoding.

Across the six input sizes, the number of frames ranged from 280 to 288 despite a hundredfold increase in observations. Dividing median construction time by frame count gives 0.024 and 1.68\,ms per frame at 1,000 and 100,000 points, respectively.

Index preparation requires one complete interval traversal. We timed batches of 1,024 seeded pair queries, including repeats, after preparing the index (Table~\ref{tab:app_lookup}). All nine conditions used Python 3.12.9, NumPy 1.26.4 and one numerical thread.

\noindent\begin{minipage}[t]{\linewidth}\vspace{0pt}\makeatletter\def\@captype{table}\makeatother
\centering\small
\caption{Frame construction for Blobs (seed 42). Values are medians of five fresh processes per input size on an Apple M3 Pro with one numerical thread. Peak resident memory includes Python, imported libraries and input data.}
\label{tab:app_build}
\begin{tabular*}{\linewidth}{@{}l@{\extracolsep{\fill}}rrr@{}}
\toprule
Points & Frames & Time (ms) & Peak (MiB) \\
\midrule
1,000   & 280 & 6.85   & 183 \\
5,000   & 283 & 25.28  & 220 \\
10,000  & 284 & 48.43  & 258 \\
25,000  & 286 & 113.99 & 391 \\
50,000  & 285 & 246.46 & 600 \\
100,000 & 288 & 484.64 & 1,023 \\
\bottomrule
\end{tabular*}
\end{minipage}
\onecolumn
\noindent\begin{minipage}[t]{\linewidth}\vspace{0pt}\makeatletter\def\@captype{table}\makeatother
\centering\small
\caption{Median preparation time for the interval index and uniform grid over five repetitions. Lookup time is per pair with the index already prepared. Depth counts child levels.}
\label{tab:app_lookup}
\setlength{\tabcolsep}{3pt}
\begin{tabular*}{\linewidth}{@{}l@{\extracolsep{\fill}}rrrr@{}}
\toprule
Input & Child levels & Interval index (ms) & Uniform grid (ms) & Pair lookup ($\mu$s) \\
\midrule
Blobs & 1 & 6.19 & 5.46 & 2.69 \\
Cross & 1 & 209.37 & 169.42 & 4.00 \\
Cross & 2 & 325.38 & 252.73 & 4.23 \\
Aggregation & 1 & 63.32 & 53.77 & 3.55 \\
Rings & 1 & 2.40 & 1.91 & 2.72 \\
Hospital & 1 & 58.77 & 49.18 & 3.59 \\
Iris & 1 & 190.46 & 171.25 & 4.03 \\
Wine & 1 & 285.56 & 248.99 & 4.38 \\
Wisconsin & 1 & 202.62 & 146.09 & 4.44 \\
\bottomrule
\end{tabular*}
\end{minipage}
\section{Questionnaire scoring and response counts}\label{app:study}

The \href{https://osf.io/ubkry}{questionnaire} adapted the repeated-video design of McNabb et al.~\cite{mcnabb2018size} (Section~\ref{sec:study_design}, Table~\ref{tab:study_summary}). Four video responses on each of 53 submitted forms gave 212 responses per item for Q1--Q7 and 53 for each post-study item (Q17--Q20).

\paragraph{Recognition key.}
For Q6, a match meant selecting an operation keyed as present or leaving an operation keyed as absent unchecked. Among 212 responses per item, the counts for present operations were 201 for computing the center, 147 for computing edge points, 183 for dividing into slices, 177 for reducing empty space, 151 for finding gradients, 184 for computing new centers, and 167 for recursion. Counts for absent operations were 165 for dividing into squares, 145 for rearranging empty space, 137 for finding outliers, 158 for introducing empty spaces, and 140 for early termination. The key excluded \emph{finding empty space}. Overall, 1,955 of 2,544 choices matched the key (mean 9.22 of 12).

\paragraph{Post-study ratings.}
Counts at ratings 1 through 5 were $(1,1,16,23,12)$ for seeing how the algorithm worked (Q17), $(2,9,18,16,8)$ for explaining it (Q18), $(1,4,13,20,15)$ for ease of following (Q19), and $(1,3,24,18,7)$ for confidence (Q20). Means across the 53 forms were 3.83, 3.36, 3.83 and 3.51, respectively. Excluding blanks and \texttt{NA}, Q8, Q9, Q21, Q22 and Q23 received 114, 98, 28, 26 and 24 written responses.

\paragraph{Model responses to the video questionnaire.}
Qwen3-VL-8B~\cite{bai2025qwen3}, Qwen3.5-9B~\cite{qwen2026qwen35}, MiniCPM-V-4.5~\cite{yu2025minicpm} and InternVL3.5-38B~\cite{wang2025internvl3} each completed three sessions. Across the 12 sessions, 35 of 48 Q3 choices matched the key. The hospital item omitted the displayed count of 13 and accepted \emph{I couldn\textquotesingle{}t tell}. All 48 Q4 responses were \texttt{FALSE}. We scored these as correct by meaning (Table~\ref{tab:human_vlm_comparison}), although the case-sensitive validator expects \texttt{False}. Session records do not establish which video frames each model received.

{\footnotesize
\setlength{\tabcolsep}{4pt}
\renewcommand{\arraystretch}{1.10}
\setlength{\LTcapwidth}{\linewidth}
\begin{longtable}{@{}p{.05\linewidth}>{\raggedright\arraybackslash}p{.45\linewidth}>{\raggedright\arraybackslash}p{\dimexpr.50\linewidth-4\tabcolsep\relax}@{}}
\caption{Summary of user-study questions and results. Q1--Q9 were asked
after each of the four videos, giving 212 video-level response
opportunities in total. Results are pooled across these responses,
except for Q3, which is reported separately for each dataset. Q17--Q23
were asked once at the end of the study ($n=53$). Counts for open-ended items exclude blanks and entries containing only NA. Q17--Q20 use a five-point rating scale, where
1 is the lowest rating and 5 is the highest; ratings of 4 or 5 indicate
agreement with the statements in Q17--Q19 and a high level of confidence
in Q20.}
\label{tab:study_summary}\\
\toprule
\textbf{Item} & \textbf{Question} & \textbf{Summary of result} \\
\midrule
\endfirsthead
\multicolumn{3}{@{}l}{\emph{Table \thetable\ (continued)}}\\
\toprule
\textbf{Item} & \textbf{Question} & \textbf{Summary of result} \\
\midrule
\endhead
\multicolumn{3}{@{}l}{\itshape After each video} \\
Q1 & The video content was easy to understand. &
90\% answer Yes. \\
Q2 & The step-by-step animation helped me understand the clustering process. &
81\% select Agree or Strongly agree. \\
Q3 & How many clusters do you see at the end? &
Blobs: 3 (94\% correct); Cross: 8 (40\% correct);
Aggregation: 6 (34\% correct); Hospital Admissions: the displayed count of 13 was unavailable. \\
Q4 & True or False: The user must specify the number of clusters before running
the algorithm. &
58\% correctly answer False. \\
Q5 & How much of the video content is understandable to you? &
Mean 72\%; 71\% rate 70\% or higher. \\
Q6 & Which of the following steps did you observe in the animation and are part
of the algorithm? (choose all that apply) &
Mean score 9.2/12, equivalent to 77\% correct. \\
Q7 & Do you think you could explain how this algorithm works to someone else? &
62\% answer Yes. \\
Q8 & What, if anything, was still unclear after watching the animation? &
114 written answers. \\

Q9 & How would you improve the animation to make the process even clearer? &
98 written answers. \\

\addlinespace[3pt]
\multicolumn{3}{@{}l}{\itshape After all four videos} \\
Q17 & I can see how the clustering algorithm works. &
Mean 3.8/5; 66\% (35/53) gave a high rating of 4 or 5. \\

Q18 & I could explain this algorithm to someone else. &
Mean 3.4/5; 45\% (24/53) gave a high rating of 4 or 5. \\

Q19 & The animation was easy to follow without feeling overwhelming. &
Mean 3.8/5; 66\% (35/53) gave a high rating of 4 or 5. \\

Q20 & How confident are you that you understand the clustering algorithm? &
Mean 3.5/5; 47\% (25/53) reported high confidence by selecting a rating
of 4 or 5. \\

Q21 & What, if anything, was still unclear after watching the videos? &
28 written answers. \\

Q22 & How would you improve the animation to make the process clearer? &
26 written answers. \\

Q23 & Do you have any recommendations on how to make the algorithm more
explainable and visible? &
24 written answers. \\
\bottomrule
\end{longtable}}

\section{Matched diagram and text-only probe}\label{app:diagram-probe}

\begin{figure}[H]
\centering
\begin{tabular}{@{}cccc@{}}
\includegraphics[width=.204\textwidth]{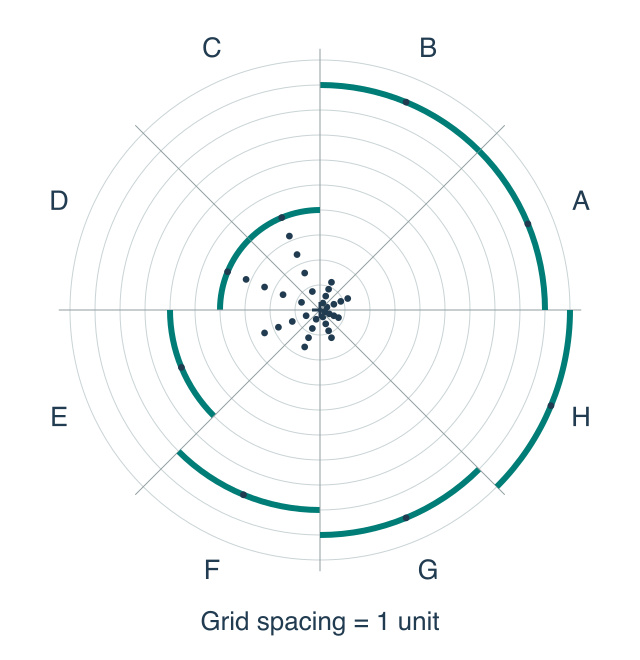}&
\includegraphics[width=.204\textwidth]{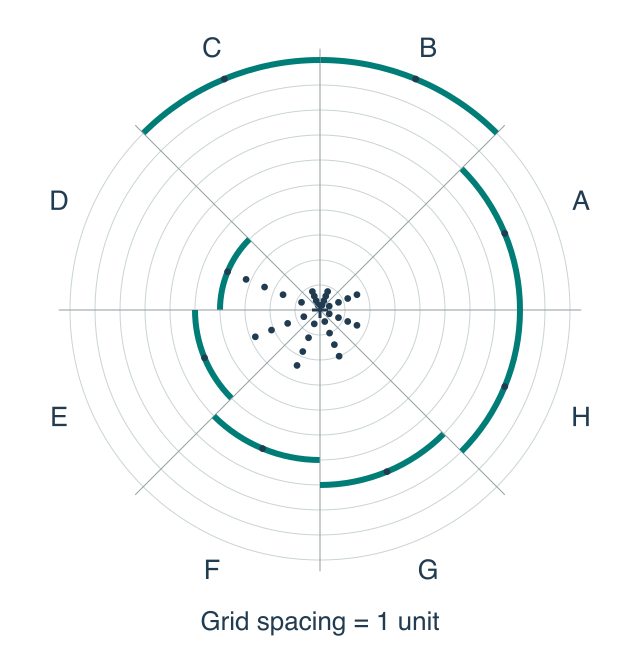}&
\includegraphics[width=.204\textwidth]{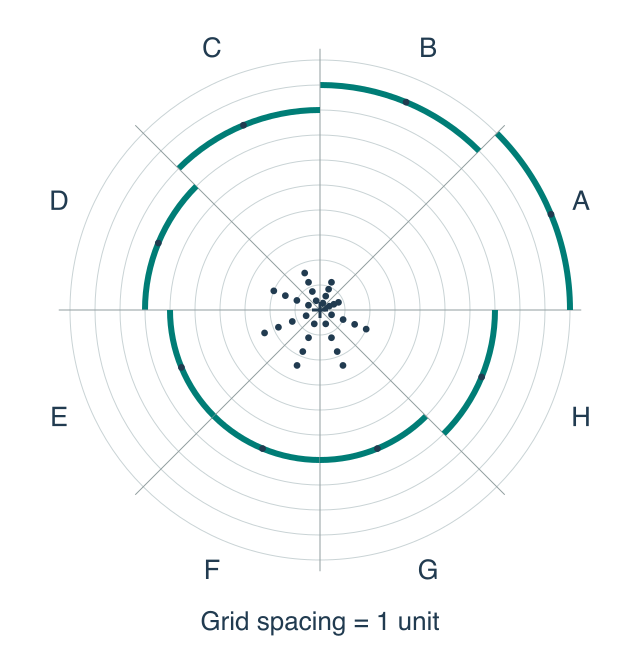}&
\includegraphics[width=.204\textwidth]{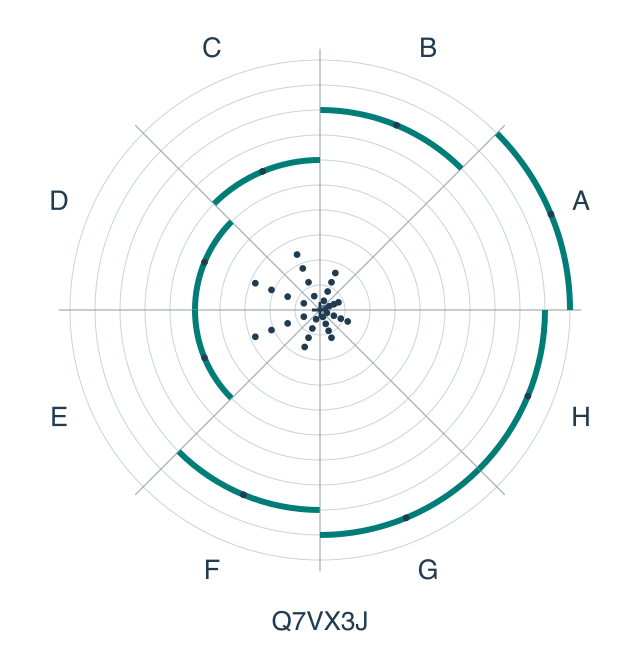}\\[-1pt]
\small L1, localize&\small S1, split or stop&\small C1, raise cutoff&\small Calibration\\[4pt]
\includegraphics[width=.204\textwidth]{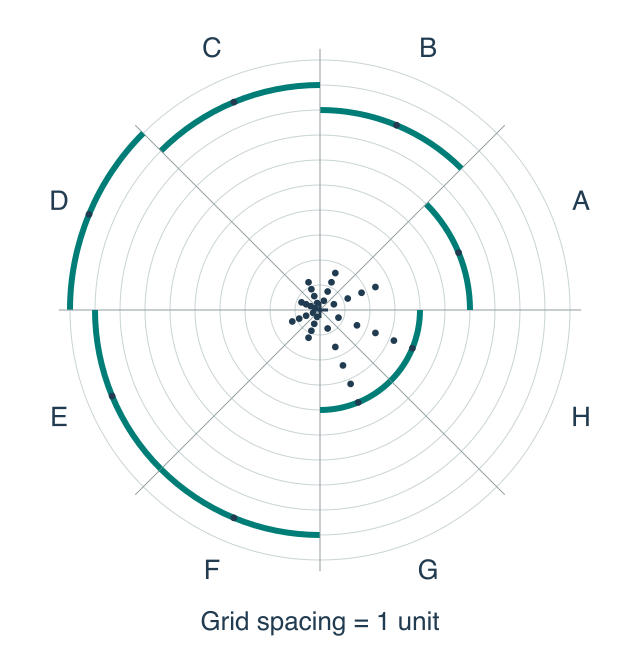}&
\includegraphics[width=.204\textwidth]{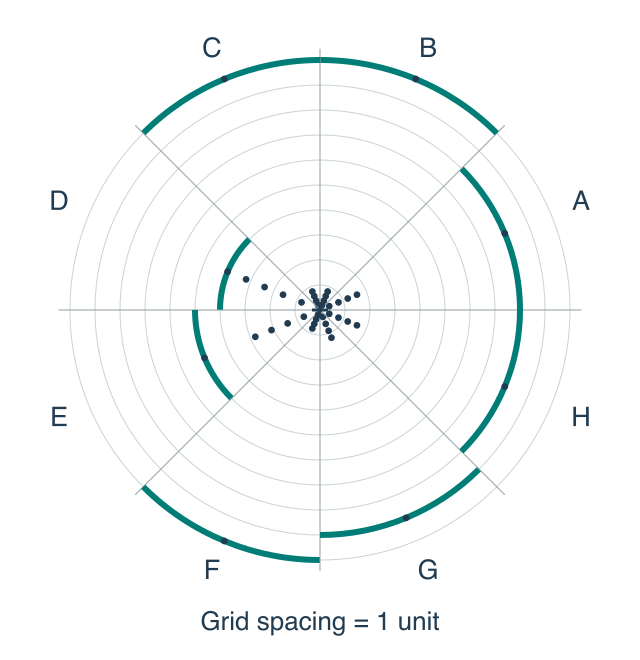}&
\includegraphics[width=.204\textwidth]{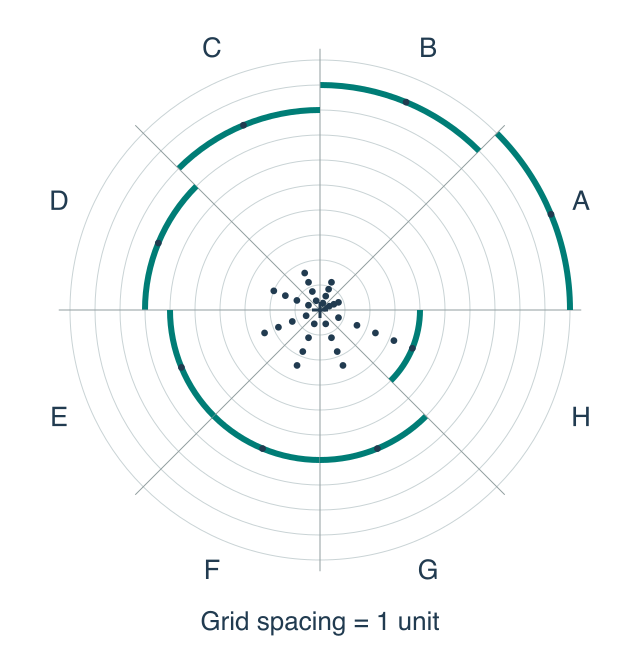}&\\[-1pt]
\small L2, localize&\small S2, split or stop&\small C2, raise cutoff&
\end{tabular}
\caption{Frozen images used for the static probe. Each teal arc shows the sector maximum, and consecutive grid rings are one radius unit apart. The six scored images form three task pairs. The separate calibration request asked for the six-character code beneath the diagram.}
\label{fig:app-probe}
\end{figure}

Each of three tasks used two diagrams with opposite correct answers (Fig.~\ref{fig:app-probe}). In each diagram, eight sectors contain five points apiece. The radii in every sector sum to 12, giving a centroid at the origin by cancellation across opposite rays. The root radius is 10. Both conditions received the same cutoff, comparison rule and answer choices. The diagram condition also showed the sector radii.

L1 and L2 ask whether edge BC or FG exceeds a cutoff of 3. S1 and S2 ask whether at least two edges exceed 3, including edge HA across the angular seam. C1 and C2 ask whether HA remains marked when the cutoff rises from 2 to 4. For example, S1 has radii $(8,10,10,4,5,6,7,8)$, with only one adjacent difference above 3. Raising the sixth radius from 6 to 10 in S2 creates a second qualifying edge and changes the answer from \texttt{LEAF} to \texttt{SPLIT}.

\begin{minipage}[t]{.48\linewidth}\vspace{0pt}\makeatletter\def\@captype{table}\makeatother
\centering
\caption{Returned choices in the primary and recovery passes. A 429 denotes a rate-limited request with no returned answer. A dash denotes an ineligible recovery cell because the primary request returned a valid choice. The recovery used the same prompts and image bytes.}
\label{tab:app-probe}
\small
\begin{tabular}{@{}llcccc@{}}
\toprule
& &\multicolumn{2}{c}{Primary pass}&\multicolumn{2}{c}{Recovery pass}\\
\cmidrule(lr){3-4}\cmidrule(l){5-6}
Case & Answer key & With image & Text only & With image & Text only\\
\midrule
L1 & BC & 429 & 429 & 429 & FG\\
L2 & FG & FG & FG & --- & ---\\
S1 & Leaf & Leaf & Split & --- & ---\\
S2 & Split & Split & Split & --- & ---\\
C1 & Lost & 429 & 429 & Lost & Lost\\
C2 & Retained & Retained & Lost & --- & ---\\
\bottomrule
\end{tabular}
\end{minipage}\hfill\begin{minipage}[t]{.485\linewidth}\vspace{0pt}

Each case and condition used a fresh request to the \texttt{gpt-6.2-sol} relay alias at medium reasoning effort. Within each task, one case was image-first and the other text-first. The unscored calibration recovered the code shown in its image. We matched answers to the allowed tokens after trimming surrounding whitespace. The underlying model revision and sampling settings were unavailable.

Four cases yielded paired responses on the first pass. Images gave four correct answers and text alone gave two. Four requests returned HTTP 429. We retried those requests once each under a post-hoc recovery plan, starting 239 seconds after the corresponding original request (16 scored requests across 12 case--condition combinations). Five cases then had paired answers, with 5/5 correct for images and 3/5 for text alone (Table~\ref{tab:app-probe}). The L1 image response remained missing, giving 5/6 versus 3/6 correct across all planned cases. Images improved two paired answers, and both conditions were correct on the other three.

\end{minipage}\par\medskip
\section{Software and reproducibility}
\label{app:reproduce}

\noindent\begin{minipage}[t]{.485\linewidth}\vspace{0pt}
\subsection{Point-pair queries}
\label{app:atlas}
The offline viewer compares the same two observations at the reference threshold and the nearest threshold where their co-membership changes. It uses common axes and follows each pair through later splits and reunions. Within each run, a pair shares a leaf when its labels agree.

At threshold 0.25, Cross rows 2 and 25 share a 143-point leaf. At 0.259293 (rounded) they occupy leaves of 96 and 152 points. They rejoin near 0.274230 (Fig.~\ref{fig:app_pair_atlas}). When several comparisons change at the same threshold, the viewer shows one limiting comparison.

For each interval the catalog records its endpoint convention, leaf assignments and a limiting sector comparison. The latter identifies the node center, adjacent sectors and all observations tied for the maximum radius on each side. An empty sector contributes zero. The five primary inputs are augmented by two-feature projections of Iris~\cite{uciIris}, Wine~\cite{uciWine} and Wisconsin Diagnostic Breast Cancer~\cite{uciWisconsin}, obtained through scikit-learn~\cite{pedregosa2011scikit}.

\par\medskip\begingroup\centering\makeatletter\def\@captype{figure}\makeatother

\includegraphics[width=.90\linewidth,height=.35\textheight,keepaspectratio]{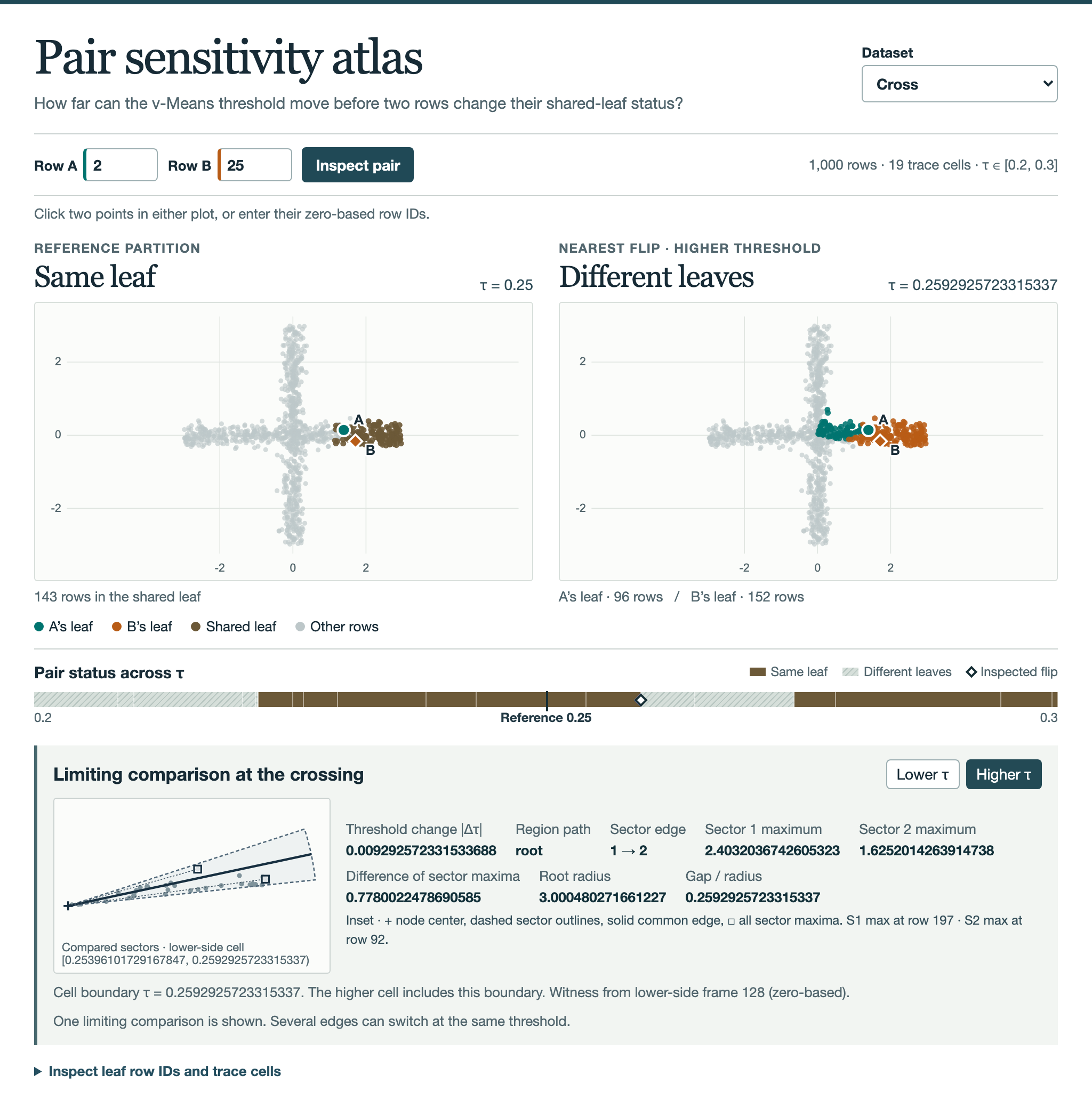}
\caption{The offline pair atlas for Cross, with rows 2 and 25 selected. The points marked A and B can be followed between the reference view and the nearest change. The strip shows a further reunion as the threshold increases. The inset displays the two sectors from the lower-threshold execution at the crossing.}\label{fig:app_pair_atlas}\par\endgroup\medskip

\end{minipage}\hfill\begin{minipage}[t]{.485\linewidth}\vspace{0pt}
\subsection{Software revision and data}
\label{app:software}
The release experiments used revision \href{https://github.com/thevisgroup/v-Means/tree/5e718dfe45fe0f6d426ac5328d3029446f775d58}{\texttt{5e718df}} of v-Means~\cite{shan2026vmeansposter,vmeansrelease} with Python 3.12. Threshold traversal, point-pair queries and deletion experiments used the same revision with the accompanying viewer patch. The tests compared cyclic boundary assignments, singleton and coincident rows, terminal memberships and limiting comparisons. Hospital observations came from the NHS England 2023--24 Diagnosis workbook~\cite{nhsdiagnosis2024} and Aggregation from the published benchmark~\cite{gionis2007clustering}.

\subsection{Inspection of limiting comparisons}
\label{app:desktop}
For the 210 hospital categories~\cite{nhsdiagnosis2024}, the standardized waiting-time and age coordinates yielded a stability interval with endpoints 0.339437 and 0.358000 (rounded) at 60 sectors, threshold 0.35 and one child level (Fig.~\ref{fig:app_threshold_panel}). The worksheet import and replay standardize arrays with different memory layouts. The endpoints differ in the last binary64 digits, but both executions identify the same two limiting comparisons.

\par\medskip\begingroup\centering\makeatletter\def\@captype{figure}\makeatother

\includegraphics[width=\linewidth,height=.43\textheight,keepaspectratio]{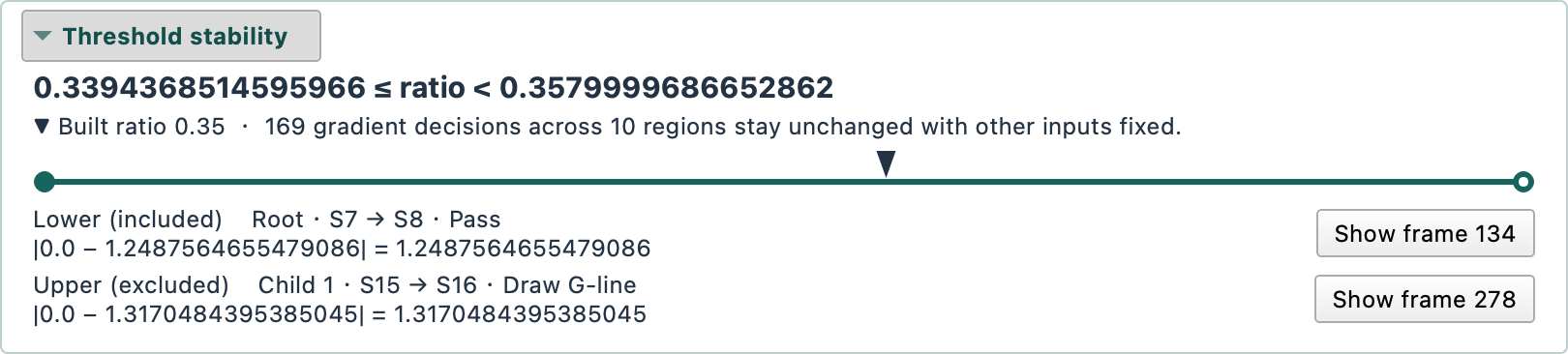}
\caption{The patched viewer reports 169 comparisons across ten regions in the standardized hospital run. The lower endpoint links to sectors 7 and 8 at the root. The upper endpoint links to sectors 15 and 16 in child region 1.}\label{fig:app_threshold_panel}\par\endgroup\medskip

During parallel child comparisons, the center and radii refer to the active child region (Fig.~\ref{fig:app_child_frame}).
\par\medskip\begingroup\centering\makeatletter\def\@captype{figure}\makeatother

\includegraphics[width=\linewidth,height=.155\textheight,keepaspectratio]{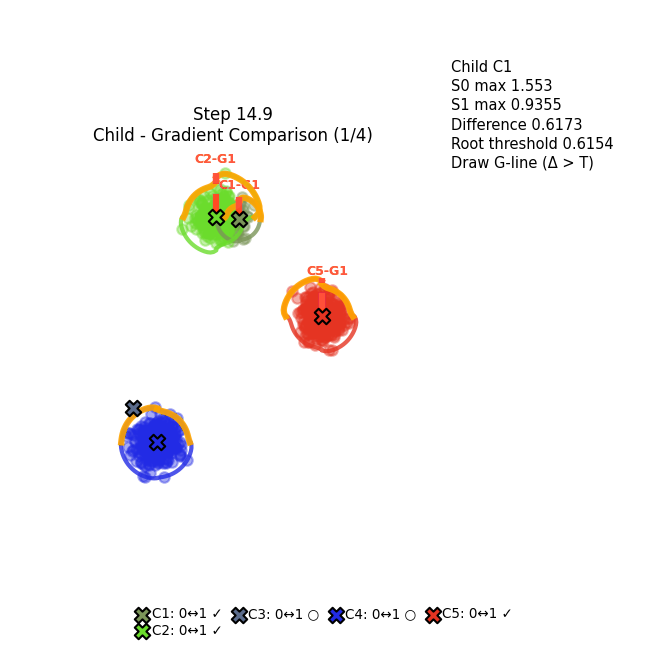}
\caption{An archived comparison frame for the first active child. This Blobs example uses 1,000 observations, seed 42, eight root sectors, a centroid, a threshold ratio of 0.05 and two child levels. The highlighted center belongs to the active region.}\label{fig:app_child_frame}\par\endgroup\medskip
\end{minipage}
\clearpage

\section{Full parameter grids}\label{app:grids}
Each grid shows the sixteen settings evaluated for one input. Columns vary sector count $s$ and rows vary threshold ratio $\tau$. The outlined cell marks the defaults ($s=60$, $\tau=0.25$). Colors identify leaf membership within each panel.
\subsection{Blobs}
\begin{figure}[!ht]\centering
\includegraphics[width=.96\linewidth,height=.70\textheight,keepaspectratio]{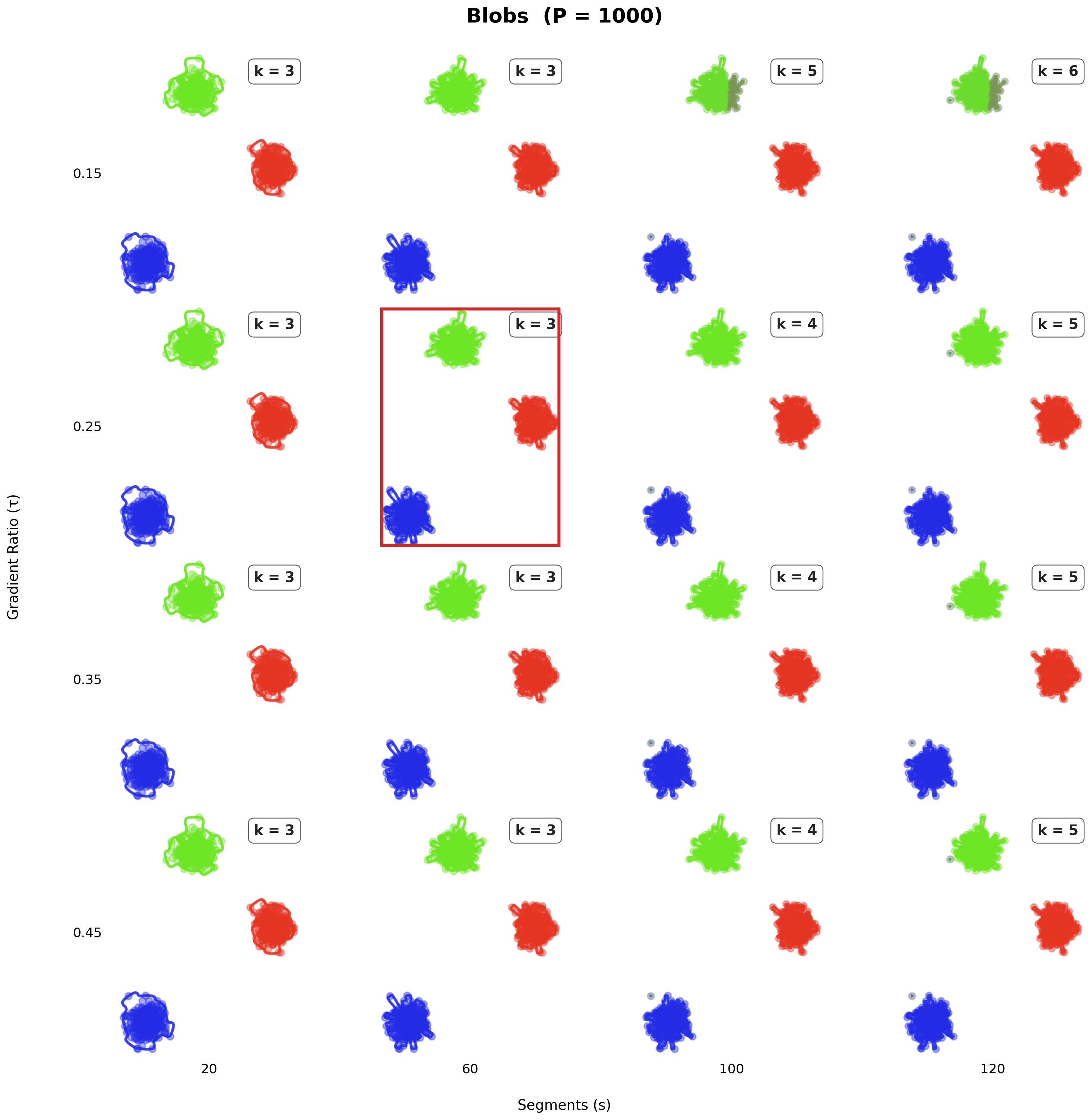}
\caption{For 1,000 points generated at seed 42, three groups persist at $s=60$ across all four thresholds. At $s=120$, five or six leaves appear. The released implementation reproduces all sixteen counts~\cite{pedregosa2011scikit,vmeansrelease}. See Table~\ref{tab:grid_blobs}.}\label{fig:appendixgrid_blobs}\end{figure}

\clearpage
\subsection{Cross}
\begin{figure}[!ht]\centering
\includegraphics[width=.96\linewidth,height=.70\textheight,keepaspectratio]{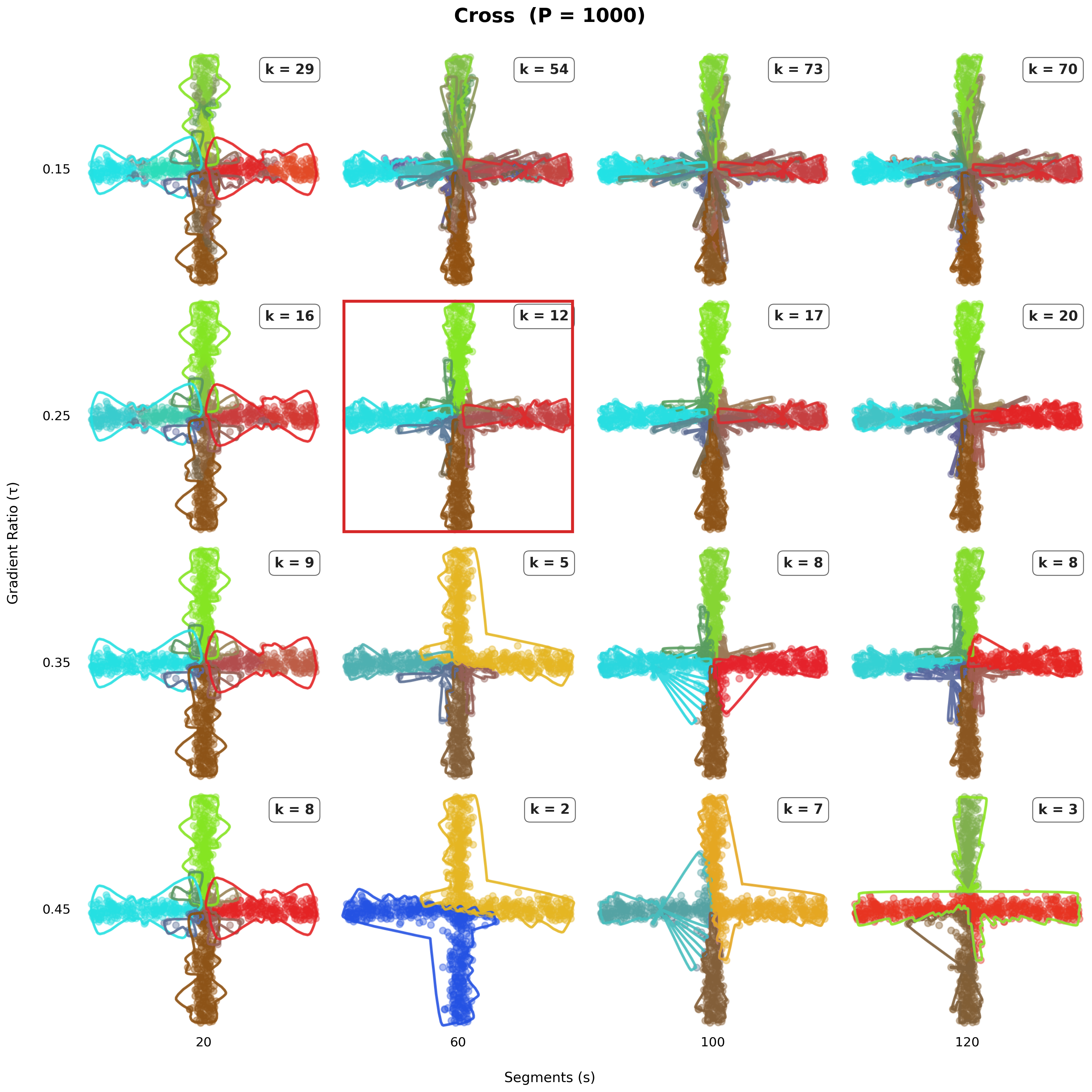}
\caption{For 1,000 generated points (seed 42) and $s=60$, raising $\tau$ from 0.15 to 0.45 reduces the count from 54 to two. The default setting produces twelve leaves~\cite{vmeansrelease}. See Table~\ref{tab:grid_cross}.}\label{fig:appendixgrid_cross}\end{figure}

\clearpage
\subsection{Aggregation}
\begin{figure}[!ht]\centering
\includegraphics[width=.96\linewidth,height=.70\textheight,keepaspectratio]{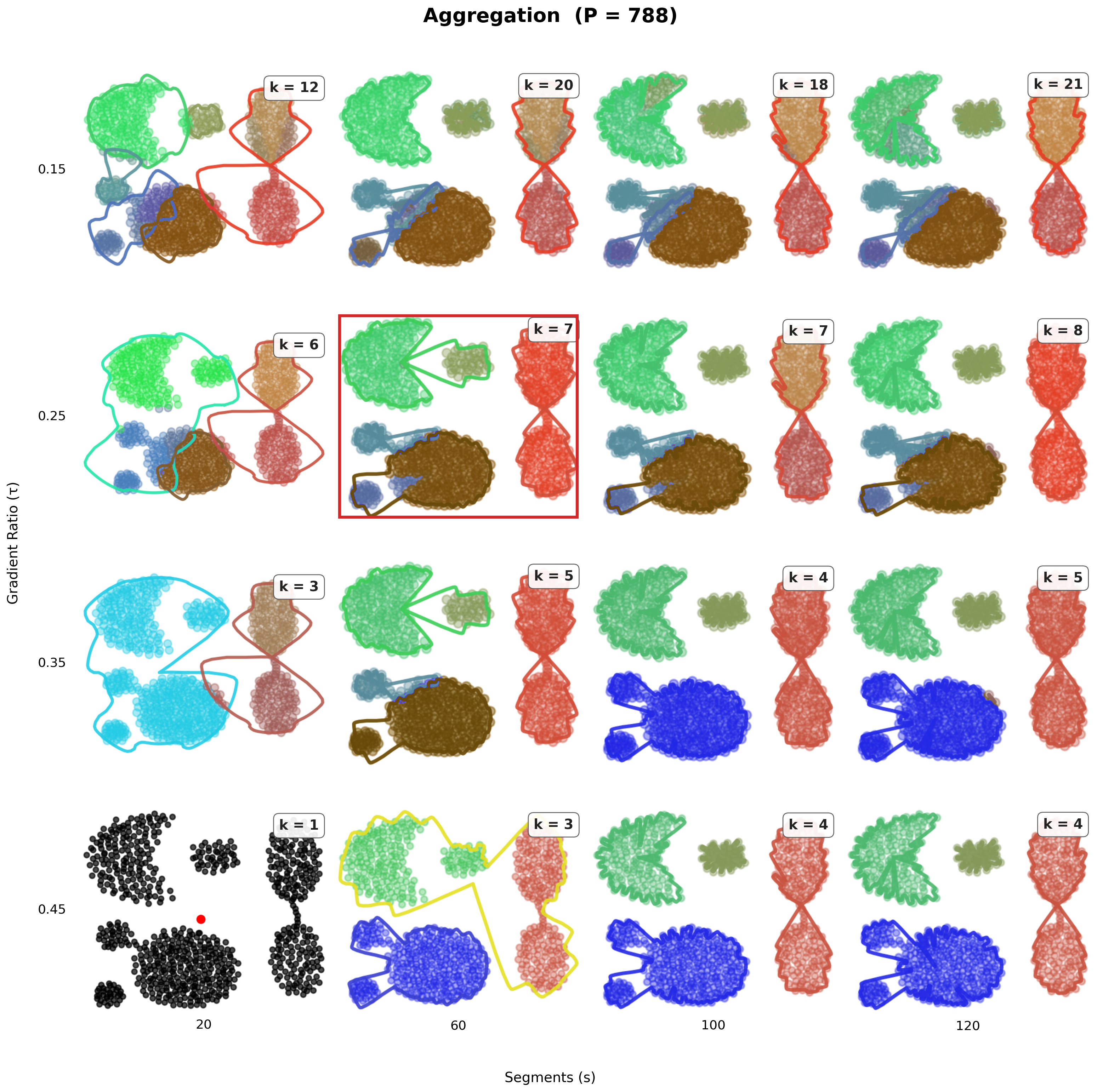}
\caption{The benchmark supplies 788 coordinates~\cite{gionis2007clustering}. With 60 sectors, the released algorithm gives seven leaves at $\tau=0.25$ and twenty at $\tau=0.15$~\cite{vmeansrelease}. See Table~\ref{tab:grid_aggregation}.}\label{fig:appendixgrid_aggregation}\end{figure}

\clearpage
\subsection{Hospital Admissions}
\begin{figure}[!ht]\centering
\includegraphics[width=.96\linewidth,height=.70\textheight,keepaspectratio]{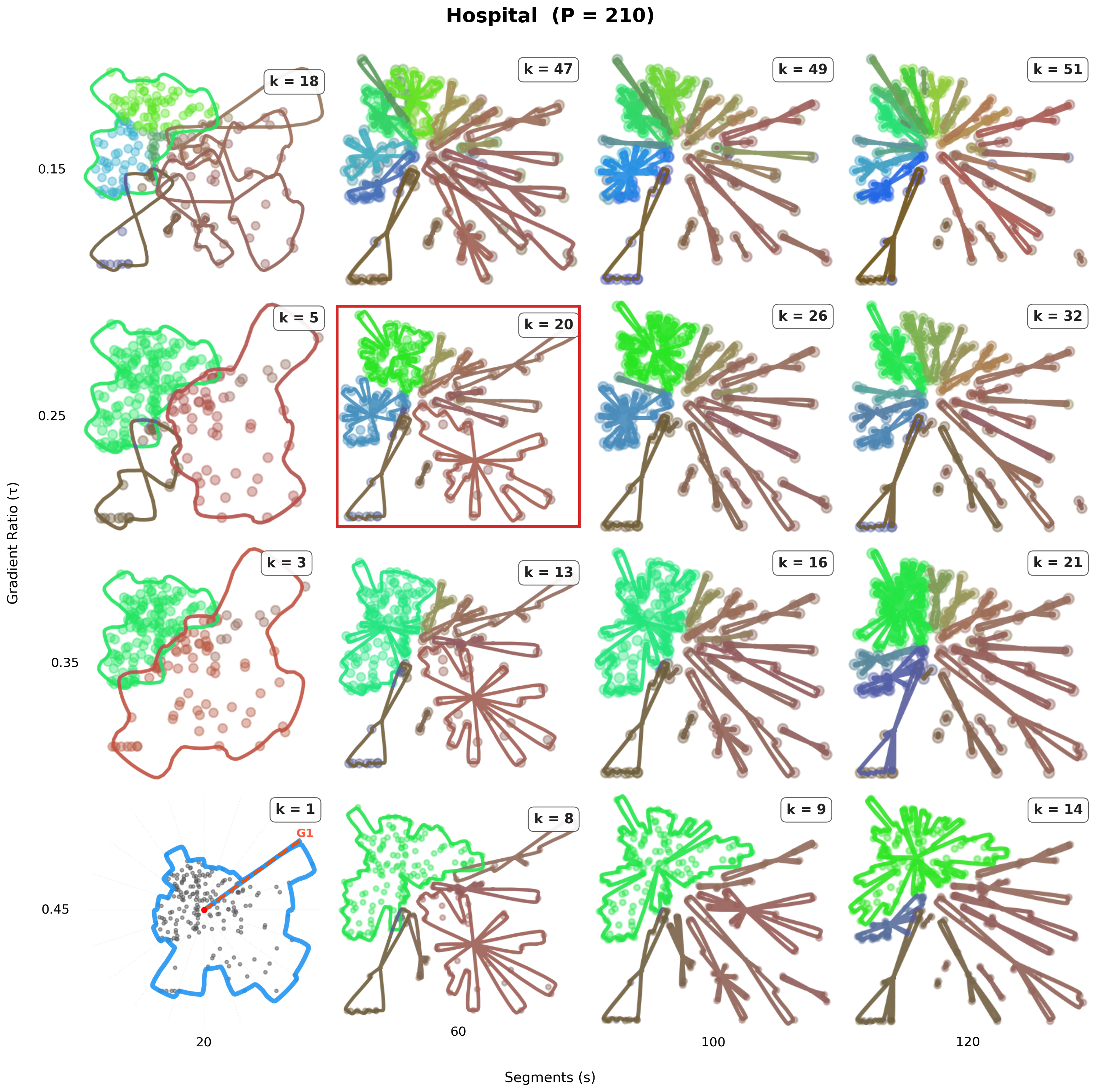}
\caption{The grid uses 210 diagnostic categories with mean waiting time and mean age~\cite{nhsdiagnosis2024}. The archived default cell shows twenty regions. With the released implementation, the same settings give nine leaves in original units and 23 in standardized coordinates. An earlier implementation that omits singleton children reproduces the archived counts after standardization. The original software revision was not recorded. See Table~\ref{tab:grid_hospital}.}\label{fig:appendixgrid_hospital}\end{figure}

\end{document}